\documentclass[aps,prd,twocolumn,preprintnumbers,superscriptaddress,10pt,showkeys]{revtex4-2}
\usepackage{graphicx}
\usepackage{dcolumn}
\usepackage{bm}
\usepackage{hyperref}
\usepackage{amsmath}
\usepackage{amssymb}
\usepackage{xcolor}
\usepackage{dsfont}
\usepackage{times}
\usepackage{orcidlink}
\newcommand{\uproman}[1]{\uppercase\expandafter{\romannumeral#1}}

\begin{document}

\title{Agnostic temperature extensions of cold dense-matter equations of state}
\author{{\orcidlink{0000-0001-8482-0951}}Sinan Altiparmak}
\email{altiparmak@itp.uni-frankfurt.de}
\affiliation{Institut f\"ur Theoretische Physik, Goethe Universit\"at, Max-von-Laue-Str. 1, 60438 Frankfurt am Main, Germany}
\author{\orcidlink{0000-0002-8669-4300}Christian Ecker}
\email{ecker@itp.uni-frankfurt.de}
\affiliation{Institut f\"ur Theoretische Physik, Goethe Universit\"at, Max-von-Laue-Str. 1, 60438 Frankfurt am Main, Germany}
\author{\orcidlink{0000-0002-1330-7103}Luciano Rezzolla}
\affiliation{Institut f\"ur Theoretische Physik, Goethe Universit\"at,
  Max-von-Laue-Str. 1, 60438 Frankfurt am Main, Germany}
\affiliation{School of Mathematics, Trinity College, Dublin 2, Ireland}
\affiliation{Frankfurt Institute for Advanced Studies,
  Ruth-Moufang-Str. 1, 60438 Frankfurt am Main, Germany}

\begin{abstract}
Model-agnostic frameworks for cold dense-matter equations of state (EOSs) have recently played a fundamental role in shaping our understanding of the plausible properties of compact stars. We here present a general model-agnostic framework that is extended to nonzero temperatures. 
Starting from a constrained cold reference EOS ensemble, we construct the pressure of beta-equilibrated matter as a function of the chemical potential and temperature, imposing constraints from perturbative QCD and chiral effective-field theory at high and low densities, respectively.
A key ingredient of our method is to express causality and thermodynamic stability of these surfaces as the positive definiteness of a single matrix. Through the Schur-complement theorem, this yields a compact criterion for identifying admissible EOSs across the full range of chemical potentials and temperatures considered. The resulting convex space of solutions can then be efficiently explored with a random walk. We demonstrate our method for EOSs that are either smooth or with a first-order phase transition. Overall, our approach provides a systematic way to explore the statistical thermodynamical properties of hot and dense matter produced in binary neutron-star mergers and highlights, for instance, that some widely used EOSs can have behaviors at high temperatures that are only marginally consistent with the agnostic prescriptions.
\end{abstract}

\keywords{equation of state, neutron stars}

\maketitle

\section{Introduction}

The equation of state (EOS) of strongly interacting matter plays a fundamental role in shaping the properties of neutron stars, controlling their structure and dynamics, both in isolation and in binary systems (see, e.g., \cite{Rezzolla2018} for a review). Unfortunately, only limited theoretical information is available about the properties of nuclear matter and in rather diverse regimes. At comparatively low density, chiral effective-field theory ($\chi$EFT)~\cite{Drischler:2021kxf} provides systematically improvable calculations of nuclear matter, including finite-temperature results over a restricted density and temperature range at $n<2\,n_s$ (here, $n_s:=0.16\,{\rm fm}^{-3}$ is the nuclear saturation number density) and $T < 20\, \rm MeV$~\cite{Keller:2022crb}, whereas perturbative QCD (pQCD)~\cite{Gorda:2023mkk} becomes applicable at sufficiently large chemical potential at $\mu\gtrsim2.6\, \rm GeV$.
Very recently, the perturbative pressure of cold dense quark matter has been completed through N3LO~\cite{Gorda:2026qhf,Karkkainen:2026yak,Abreu:2026jes}, providing improved high-density information at zero temperature.

At zero temperature, the gap between controlled low- and high-density theory has been explored extensively using model-agnostic EOS ensembles (see, e.g., \cite{Kurkela:2014vha, Annala:2019puf, Huth:2021bsp, Annala:2021gom, Altiparmak:2022bke, Ecker:2022dlg, Somasundaram:2022ztm, Komoltsev:2024lcr, Rutherford:2024srk, Brandes:2024wpq, Blomqvist:2025cxe, Gorda:2025aiu}). While these zero-temperature EOSs are adequate to describe the properties of isolated stars, they become inaccurate considering the high densities and temperatures reached when neutron stars merge in binary systems~\cite{Baiotti2016, Perego:2019adq, Radice2020b}, calling for an agnostic temperature extension of cold nuclear-matter EOSs. In this case, the problem is qualitatively different since the EOS becomes a thermodynamic surface $p(\mu, T)$ whose dependence on $\mu$ and $T$ is coupled by Maxwell relations, stability, and causality.

Several strategies have been developed to extend cold EOSs to nonzero temperatures, ranging from effective thermal prescriptions and parametric expansions~\cite{Raithel:2019gws, Raithel:2021hye, Mroczek:2024sfp, Gholami:2025yqf} to lattice-QCD-informed constructions incorporating critical behavior~\cite{Parotto:2018pwx, Kapusta:2022pny, Mroczek:2022oga, Gyure:2026stu}. These approaches provide controlled descriptions within their respective ans\"atze, but do not attempt to sample the full space of thermodynamically admissible surfaces between low- and high-density QCD constraints. Complementary, model-dependent information on the strongly coupled regime has been obtained from holography, both in top-down constructions~\cite{Kovensky:2026zdd} and in bottom-up models constrained by lattice QCD and dense-matter theory~\cite{Grefa:2021qvt, Demircik:2021zll, Ecker:2025vnb, Jokela:2026jkh}.

We here instead present a model-agnostic method that aims to extend any given EOS as a function of $\mu$ at fixed temperature together with $T$-dependent boundary conditions at fixed low and high chemical potentials throughout a defined region in the $(\mu, T)$ plane. A key aspect of our method is to formulate thermodynamic stability and causality as the positive definiteness of a single matrix $\mathcal{A}_p$ that depends linearly on the pressure $p$ and its derivatives. This linear dependence allows us to construct admissible solutions satisfying prescribed boundary conditions using a semidefinite program and to efficiently explore the resulting solution space through a random walk. While general in principle, we demonstrate our method in a specific setup: (i) for the fixed-$T$ boundary conditions we assume $T=0$ EOSs constructed using the linear-sound-speed parametrization; (ii) at fixed low- and high-chemical-potential slices, we assume $T$-dependent boundary conditions informed by $\chi$EFT and pQCD, respectively; and (iii) we separately consider scenarios with and without an explicit first-order phase transition somewhere between the low- and high-density limits.

The paper is organized as follows. In Sec.~\ref{sec:EOS}, we introduce the EOS construction, specify the assumed boundary conditions (Sec.~\ref{sec:bc}), explain how stability and causality are incorporated (Sec.~\ref{sec:stability}), describe how cold EOSs are extended to finite temperature (Sec.~\ref{sec:lift}), and discuss how first-order phase transitions are included (Sec.~\ref{sec:PT}). In Sec.~\ref{sec:method} we present our method of finding admissible finite-$T$ EOSs for given boundary conditions and the Bayesian analysis used to assess their compatibility with theory and observations (Sec.~\ref{sec:bayesian}). In Sec.~\ref{sec:results} we report results for smooth EOSs (Sec.~\ref{sec:hermitelift}) and EOSs with explicit first-order phase transitions (Sec.~\ref{sec:twophase}). We summarize, conclude and point out future directions in Sec.~\ref{sec:summary}. Several appendices summarize our motivation for using a single chemical potential (App.~\ref{app:single-mu}), some background on semidefinite programs (App.~\ref{app:SDP}), and the convergence of the temperature extensions (App.~\ref{sec:convergence}). Throughout this work, we use units with $c=\hbar=k_B=1$, unless stated otherwise.

\section{Equation of state construction}\label{sec:EOS}

We work in the grand-canonical ensemble and assume beta equilibrium and charge neutrality, reducing the thermodynamic state to two independent variables, the temperature $T$ and a single chemical potential $\mu$~\footnote{A slight subtlety is that, after imposing beta equilibrium and charge neutrality, the chemical potential conjugate to the baryon number density is the neutron chemical potential rather than the baryon chemical potential, see App.~\ref{app:single-mu}.}. The pressure is then given by
\begin{equation}\label{eq:omega}
p(\mu,T)=-e(\mu,T)+T\,s(\mu,T)+\mu\,n(\mu,T)\,,
\end{equation}
where $e$ is the energy density, while $s=\partial_Tp$ and $n=\partial_\mu p$ are the entropy and number densities which by virtue of being derived from a single potential automatically respect Maxwell's relation $\partial_T n=\partial_\mu s$. Additional quantities that will be employed in the following are the enthalpy density and the susceptibility, which are defined, respectively, as
\begin{equation}
w := e+p=\mu n+Ts\,,\quad \chi := \partial_\mu n\,.
\end{equation}

\subsection{Space of solutions and boundary conditions}
\label{sec:bc}

In our construction of $T$-dependent EOSs, the space of possible solutions can be represented as a rectangular domain of the $(\mu, T)$ plane
\begin{equation}
 \mathcal{D} := [\mu_{L}, \mu_{H}]  \times [T_L, T_H]\,,
\end{equation}
where the EOSs assume physically motivated values on some of the domain boundaries. More specifically, we set $T_L = 0$ and $T_H=100\, \rm MeV$, allowing us to incorporate a zero-temperature EOS construction while avoiding potential critical behavior expected at temperatures beyond $100\, \rm MeV$. Likewise, we set $\mu_L := 0.953$ GeV, corresponding to a number density of $0.5\,n_s$ of the beta-equilibrium slice of the Hempel--Schaffner-Bielich (HS) model~\cite{Hempel:2009mc}, as implemented in the SFHo EOS~\cite{Moller:1996uf, Steiner:2012rk} from the CompOSE database~\cite{Typel:2013rza, CompOSECoreTeam:2022ddl} to which we match at $\mu_L$ and which lies inside the N3LO $1\,\sigma$ band of Ref.~\cite{Keller:2022crb}. 
At $\mu_H := 2.6,{\rm GeV}$ our EOS is matched to the finite-temperature pQCD EOS of Ref.~\cite{Kurkela:2016was}.\footnote{While this work was being finalized, the complete N3LO pressure of cold and dense quark matter became available, together with the corresponding detailed four-loop calculation and an independent computation~\cite{Gorda:2026qhf,Karkkainen:2026yak,Abreu:2026jes}.
These results currently apply to $T=0$, whereas our construction requires the finite-temperature boundary data $p_H(T)$, $n_H(T)$, and $\chi_H(T)$ over the entire interval $0\leq T\leq T_H$.
We therefore retain the N2LO finite-temperature boundary conditions in the present analysis and leave a systematic investigation of the new N3LO input for future work.}
These choices for the boundaries of our EOS space of solutions are thus motivated by the availability of constraints from $\chi$EFT and pQCD in the corresponding low- and high-density regimes, respectively.

\begin{figure}
    \centering
    \includegraphics[width=0.48\textwidth]{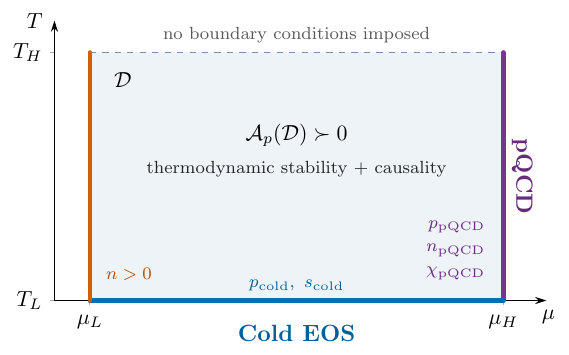}
    \caption{Schematic diagram of the space $(\mu \times T)$ in which the agnostic EOSs are constructed. At $\mu_H$ we specify $p, n, \chi$, while at $\mu_L$ we only demand $n>0$; on the edge at $T=0$ we construct the cold EOSs and impose $s=0$. In the interior and along the boundaries we demand causality and thermodynamic stability, enforced by the condition $\mathcal{A}_p(\mathcal{D}) \succ 0$.}
    \label{fig:bc}
\end{figure}

Using Fig.~\ref{fig:bc} as a reference, we then define boundary conditions along three of the four edges of the domain $\mathcal{D}$. In particular, on the $\mu = \mu_L$ slice we require
\begin{equation}\label{eq:npos}
   n_L (T) := n(\mu_L, T) > 0 \qquad \forall\, T \in [T_L,T_H] \, ,
\end{equation}
which is necessary for the EOS to admit a stable continuation to $\mu = 0$, where $n(0, T) = 0$. As we will discuss in Sec.~\ref{sec:stability}, the stability condition will then enforce a positive number density throughout the whole domain and $p(\mu_L, T) > 0$ for EOSs with positive cold pressures. At the high-density boundary, we impose the aforementioned pQCD pressure for quark matter in beta equilibrium, $p_{\beta}^{\rm pQCD}$, together with the corresponding number density and susceptibility
\begin{align}
p_H(T) := p(\mu_H, T) &= p_{\beta}^{\rm pQCD}(\mu_H, T; X)\,, \label{eq:pH}\\
n_H(T) := n(\mu_H, T) &= \left.\partial_\mu p_{\beta}^{\rm  pQCD}\right|_{\mu=\mu_H}\,, \label{eq:nH}\\
\chi_H(T) := \chi(\mu_H, T) &= \left.\partial_\mu^2 p_{\beta}^{\rm pQCD}\right|_{\mu=\mu_H}\, ,
\label{eq:chiH}
\end{align}
where we take the renormalization-scale parameter $X$ to be in the range $[0.5, 2]$ and treat it as an additional free parameter that is varied when generating cold EOSs [cf. the semicolon in Eq.~\eqref{eq:pH}].

The remaining boundary conditions need to be specified on the slice $T=T_L=0$, which is where our agnostic cold EOSs are constructed. On this edge, we uniformly sample $X\in[0.5,2]$ and construct a piecewise-linear parametrization of the squared sound speed~\cite{Annala:2019puf, Altiparmak:2022bke} between $\mu_L$ and $\mu_H$
\begin{equation}
  c_s^2(\mu)=\frac{(\mu_{k+1}-\mu)c_{s, k}^2+(\mu-\mu_k)c_{s, k+1}^2}{\mu_{k+1}-\mu_k} \,,
  \label{eq:cs2_linear}
\end{equation}
with $\mu_k\leq\mu\leq\mu_{k+1}$. More specifically, we randomly sample intermediate points $(\mu_k, c_{s, k}^2)$ satisfying $\mu_L<\mu_k<\mu_H$ and $0<c_{s, k}^2<1$, while fixing the endpoint values to ensure compatibility with the low- and high-density boundary conditions
\begin{equation}
  \label{eq:cs-boundary}
  c_s^2(\mu_{L}) = \frac{n_{0, L}}{\mu_L \, \chi_{0, L}} \,,
  \qquad 
     c_s^2(\mu_{H}) = \frac{n_{0, H}}{\mu_H \, \chi_{0, H}} \, ,
\end{equation}

The cold EOS is now obtained via standard thermodynamic relations as
\begin{align}
  \label{eq:n0}
    &n_0(\mu) = n_{
      0, L}\, \exp\!\left[\int_{\mu_L}^{\mu}\frac{\mathrm{d}\mu'}{\mu'\, c_s^2(\mu')}\right]\,,\\
    \label{eq:p0}
    &p_0(\mu) = p_{0, L} + \int_{\mu_L}^{\mu} \mathrm{d}\mu' n_0(\mu')\,,\\
    \label{eq:chi0}
    &\chi_0(\mu)= \frac{n_0(\mu)}{\mu \, c_s^2(\mu)} \, .
\end{align}

In Eqs.~\eqref{eq:cs-boundary}--\eqref{eq:chi0}, $n_{0, L}, p_{0,L},\chi_{0, L}$ are integration constants that are matched to the cold beta-equilibrium slice of the representative SFHo EOS at $\mu_L$. At high density, $n_{0, H}$ and $\chi_{0, H}$ are defined by the zero-temperature value of Eqs.~\eqref{eq:nH}--\eqref{eq:chiH}. For later use, we also define $p_{0, H} := p_H(0)$. By suitably choosing the intermediate $(\mu_k, c_{s, k}^2)$-tuples, a match to the $T = 0$ pQCD EOS, Eqs.~\eqref{eq:pH}--\eqref{eq:chiH}, is ensured up to the second derivative in $p$. In order to be in agreement with the third law of thermodynamics, we also impose
\begin{equation}
  \label{eq:s0}
    s_0(\mu) := \partial_T p\, \Big|_{T=0} = 0 \, .
\end{equation}
To recap, we demand that: at $\mu=\mu_L$ the condition $n(\mu_L, T) > 0$ should be satisfied [see Eq.~\eqref{eq:npos}], at $\mu=\mu_{H}$ the EOSs should satisfy the pQCD constraints [see Eqs.~\eqref{eq:pH}--\eqref{eq:chiH}], and at $T=T_{L} = 0$ the EOSs should coincide with their cold counterparts with $s(\mu,0) = 0$ [see Eqs.~\eqref{eq:p0} and \eqref{eq:s0}].

\subsection{Thermodynamic stability and causality}
\label{sec:stability}

In addition to the boundary conditions discussed above, we require $p$ to represent thermodynamically stable and causal matter. While the latter condition translates to requiring that $c_s^2 < 1$, thermodynamic stability requires local convexity of the pressure, which translates to positive definiteness of the Hessian matrix
\begin{equation}\label{eq:hessian}
\mathcal H_p:=
\begin{pmatrix}
\partial_\mu^2p & \partial_\mu\partial_Tp\\
~\\
\partial_\mu\partial_Tp & \partial_T^2p
\end{pmatrix}
=
\begin{pmatrix}
\partial_\mu n & \partial_T n\\
~\\
\partial_\mu s & \partial_T s
\end{pmatrix}
\succ0\, .
\end{equation}
Such a condition is equivalent to
\begin{equation}
\partial_\mu n> 0\quad {\rm and}\quad \det\mathcal H_p=\partial_\mu n\, \partial_Ts-(\partial_Tn)^2>0\,,
\end{equation}
which also implies $\partial_Ts>0$. Since we also require $n_L > 0$ [Eq.~\eqref{eq:npos}] and $p_0(\mu) > 0$, positive definiteness of $\mathcal{H}_p$ guarantees that $n>0$ and $p > 0$ are satisfied throughout $\mathcal{D}$.

\begin{figure}
    \centering
    \includegraphics[width=0.48\textwidth]{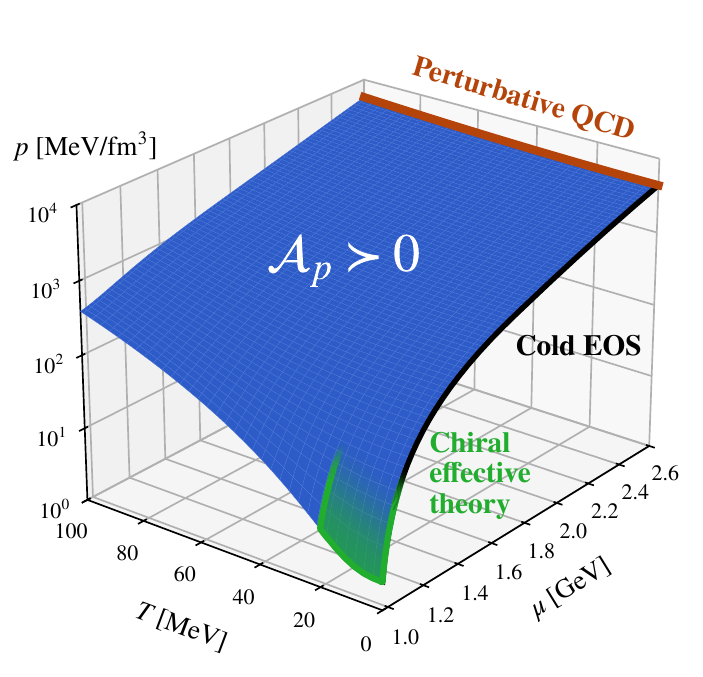}
    \caption{Overview of a representative temperature-extended EOS. The black line at $T=0$ reports the cold part of the EOS, while the constraints from $\chi$EFT and pQCD are shown with a green shading and red line, respectively. On the $p(\mu,T)$ surface, the EOS is thermodynamically stable and causal, thus satisfying the condition $\mathcal A_p(\mu, T)\succ 0$.}
        \label{fig:overview}
\end{figure}

Defining now $\vec{\nabla}{p} := (n, s)^\intercal$, the adiabatic sound speed can then be written as
\begin{equation}
  \label{eq:cs-schur}
  c_s^2 := \left(\frac{\partial p}{\partial e}\right)_{\frac{s}{n}} =\frac{\vec{\nabla}{p}^\intercal \, \mathcal H^{-1}_p \, \vec{\nabla}{p}}{w}\, .
\end{equation}
Since $w>0$ for our parametrizations at the boundary, stability ensures a positive continuation of the enthalpy density into the domain. Positive definiteness of $\mathcal{H}_p$ also ensures that $\vec{\nabla}{p}^\intercal \, \mathcal{H}^{-1}_p \, \vec{\nabla}{p} > 0$ such that $c_s^2 > 0$ follows automatically from Eq.~\eqref{eq:hessian}. However, causality, i.e., $c_s^2 <c_{\max}^2 \leq 1$ is not guaranteed. Identifying $w\, c_{\max}^2-\vec{\nabla}{p}^\intercal \, \mathcal H^{-1}_p \, \vec{\nabla}{p}$ as the Schur complement of $\mathcal H_p$ in the matrix
\begin{equation}
  \label{eq:augmented}
\mathcal A_p:=
\begin{pmatrix}
  \mathcal H_p & \vec{\nabla}{p}\\
  ~\\
\vec{\nabla}{p}^\intercal & w \, c_{\max}^2
\end{pmatrix}  \in \mathbb{R}^{3 \times 3}\,,
\end{equation}
the Schur-complement theorem~\cite{Zhang:2005} elegantly unites the two constraints $\mathcal H_p\succ0$ and $c_s^2 < c_{\max}^2$ into the equivalent constraint $\mathcal A_p\succ0$,
\begin{equation}
  \label{eq:master}
\mathcal{A}_p \succ 0 \quad \Leftrightarrow \quad \mathcal{H}_p \, \succ 0 \quad {\rm and}\quad c_s^2 < c_{\max}^2 \, .
\end{equation}
Thus, $\mathcal{A}_p \succ 0$ provides a compact master condition for causality and thermodynamic stability that has to be respected in each phase of dense matter (see Fig.~\ref{fig:overview}). In this work, we will set $c_{\text{max}}^2 = 1$.

With all constraints at hand, we can formally define our notion of admissible single-phase EOSs within the smooth class considered in the present implementation as the function space $\varphi$, whose elements are twice continuously differentiable functions on $\mathcal{D}$ that fulfill the condition $\mathcal{A}_p(\mu,T)\succ0$ everywhere and satisfy the prescribed boundary conditions (BCs) from Sec.~\ref{sec:bc}.
\begin{equation}
  \label{eq:phi}
    \varphi := \{p \in C^2(\mathcal{D}) ~ | ~
    \mathcal{A}_p(\mathcal{D}) \succ 0 \, \, {\rm and} \, \, p \,
    \text{satisfies BCs} \} \, .
\end{equation}
The $C^2$ regularity imposed here is a simplifying assumption of the present implementation. In particular, the low-temperature pQCD pressure is known to contain non-Fermi-liquid contributions of the form $T^2\ln(T/\Lambda)$~\cite{Kurkela:2016was}, which vanish together with their first temperature derivative as $T\to0$ and are not twice continuously differentiable at $T=0$. As commonly done when employing finite-order pQCD constraints also at zero temperature, we here neglect such contributions, but we have checked that their numerical effect in the regime relevant for our boundary conditions is very small. At the same time, such contributions can be incorporated straightforwardly by including the corresponding nonanalytic temperature dependence among the functions $g_i$ in Eq.~\eqref{eq:lift} and imposing the $T=0$ conditions through the appropriate limiting values.

A core property of $\varphi$ that will be leveraged to explore its elements is its convexity. In other words, if $p_1 \, , p_2 \in \varphi$, then each EOS along the ``straight line'' connecting $p_1 \, \text{and} \, p_2$ is also in $\varphi$. This can be easily seen by linearly interpolating $p_1 \, \text{and}\, p_2$ at every point $(\mu, T)$ with
\begin{equation}
p(\mu, T;\lambda) := \lambda p_1(\mu, T) + (1-\lambda)p_2(\mu, T)\,,
\end{equation}
for $\lambda \in [0, 1]$ and inserting $p(\mu, T;\lambda)$ into Eq.~\eqref{eq:augmented}, yielding
\begin{equation}
  \label{eq:Alambda}
    \mathcal{A}_{p}(\mu, T;\lambda) = \lambda \mathcal{A}_{p_1}(\mu, T) + (1-\lambda)\mathcal{A}_{p_2}(\mu, T) \, .
\end{equation}

Since $\mathcal{A}_p$ depends only linearly on $p$, the superposition $\mathcal{A}_{p}(\mu, T;\lambda)$ expands into two terms which are both positive definite, because $\mathcal{A}_{p_1} \, , \mathcal{A}_{p_2} \succ 0$ for $(\mu, T) \in \mathcal{D}$ and $0 \leq \lambda \leq 1$ by construction. Furthermore, since the sum of positive definite matrices is also positive definite it follows that $\mathcal{A}_{p}(\mu, T;\lambda) \succ 0$. Lastly, since $p_1$ and $p_2$, as well as their derivatives prescribed by the BCs, coincide at $T=0$ and $\mu=\mu_H$, $p(\mu,T;\lambda)$ will satisfy the same BCs there, while at $\mu=\mu_L$ the condition $n_L>0$ is preserved because $\lambda n_1+(1-\lambda)n_2>0$. Hence, $p(\mu,T;\lambda)\in\varphi$. Evidently, the convexity of $\varphi$ is rooted in the fact that $\mathcal{A}_p$ depends linearly on $p$, which promotes $\mathcal{A}_p \succ 0$ to a \textit{linear matrix inequality} (LMI).

\subsection{Temperature extension}
\label{sec:lift}
To construct finite-temperature EOSs that satisfy the prescribed boundary conditions while retaining the linear dependence of $\mathcal{A}_p$ on the pressure, we parametrize the pressure as
\begin{equation}
    \label{eq:lift}
    p(\mu,T;\vec{\theta})=g_0(\mu,T)+\sum_{i=1}^{N}\theta_i g_i(\mu,T)\,,
\end{equation}
where $g_0$ is a reference pressure surface, $g_i$ are smooth deformation functions, and $\theta_i$ are free coefficients. The reference surface $g_0$ satisfies the prescribed boundary conditions, while the functions $g_i$ satisfy the corresponding homogeneous boundary conditions, vanishing at $\mu = \mu_H$ and $T=0$, and therefore ensuring that the boundary data remain unchanged for arbitrary values of the coefficients $\theta_i$. The choice of deformation functions defines the space of pressure surfaces accessible to the parametrization, which can be systematically enlarged by including additional linearly independent functions. While the parametrization in Eq.~\eqref{eq:lift} does not rely on a particular choice of functions, we consider below two specific realizations and investigate how this choice affects the resulting ensemble of admissible EOSs.

More specifically, motivated by the availability of $\chi$EFT data at low density, we introduce what we refer to as the \textit{Hermite extension} with six free parameters that deliberately have an impact on the EOS along the $\mu_L$ slice, which we parametrize as
\begin{align}
   p_L(T;\vec{\theta})    &= p_{0, L}    + \theta_1T^2+\theta_2T^3\,, \label{eq:pL}\\
   n_L(T;\vec{\theta})    &= n_{0, L}    + \theta_3T^2+\theta_4T^3\,, \label{eq:nL}\\
   \chi_L(T;\vec{\theta}) &= \chi_{0, L} + \theta_5T^2+\theta_6T^3\,. \label{eq:chiL}
\end{align}
Note that we omit the linear terms such that both the third law $\partial_T p_L(0;\vec{\theta}) = 0$, and the Maxwell relation $\partial_\mu s_0(\mu_L;\vec{\theta}) = \partial_T n_L(0;\vec{\theta}) = 0$, are satisfied at the lower left corner of the space $\mathcal{D}$. Combined with both the pQCD constraint and the form of the cold EOS $p(\mu,0)$, we can now build a parametrization of the EOS at all three edges shown in Fig.~\ref{fig:bc}. Using the six quintic Hermite basis functions $H_1,...,H_6$ on $[0,1]$ then allows us to construct $g_i$ which smoothly extend the EOS of the boundary into the interior of $\mathcal{D}$. The quintic Hermite functions are defined by their values and their first and second derivatives at the two endpoints
\begin{equation}
  \label{eq:hermite}
  \begin{aligned}
    H_i^{(k)}(0) &= \delta_{i,\,k+1}\,, & H_i^{(k)}(1) &= 0\,, && i=1,2,3\,,\\
    H_i^{(k)}(0) &= 0\,, & H_i^{(k)}(1) &= \delta_{i-3,\,k+1}\,, && i=4,5,6\,,
  \end{aligned}
\end{equation}
with $k=0,1,2$. Defining
\begin{equation}
\Delta_\mu := \mu_H - \mu_L\,, \quad x := \frac{\mu-\mu_L}{\Delta_\mu}\,, \quad
y := \frac{T}{T_H}\,,
\end{equation}
we can construct the parameter-independent part as
\begin{equation}
  \label{eq:g0}
\begin{aligned}
  g_0(\mu, T) ={}&
  p_{0, L}\, H_1(x) + \Delta_\mu\, n_{0, L}\, H_2(x) + \Delta_\mu^2 \chi_{0, L}\, H_3(x) \\
    &+  p_H(T)\, H_4(x) + \Delta_\mu\,  n_H(T)\, H_5(x) \\
    &+ \Delta_\mu^2 \chi_H(T)\, H_6(x) + \left(1-y^2\right)^2 \tilde p_0(\mu) \, ,
\end{aligned}
\end{equation}
with
\begin{equation}
\begin{aligned}
    \tilde p_0(\mu) ={}& p_0(\mu) - p_{0, L}\, H_1(x) - \Delta_\mu\, n_{0, L}\, H_2(x) \\
    &- \Delta_\mu^2 \chi_{0, L}\, H_3(x) - p_{0, H}\, H_4(x) \\
    &- \Delta_\mu\, n_{0, H}\, H_5(x) - \Delta_\mu^2 \chi_{0, H}\, H_6(x)\, .
\end{aligned}
\end{equation}
The remaining basis functions belonging to the six free parameters are
\begin{equation}\label{eq:gi}
\begin{aligned}
    g_1 &= T^2 H_1(x)\,,                 & g_2 &= T^3 H_1(x)\,,  \\
    g_3 &= \Delta_\mu\, T^2 H_2(x)\,,    & g_4 &= \Delta_\mu\, T^3 H_2(x)\,,  \\
    g_5 &= \Delta_\mu^2 T^2 H_3(x)\,,    & g_6 &= \Delta_\mu^2 T^3 H_3(x) \, .
\end{aligned}
\end{equation}
In this construction, the behavior of the $H_i$ is exploited such that they exactly reproduce the parameter-independent cold and pQCD EOS at their respective slices. For instance, at $\mu=\mu_H$ ($x=1$) all $g_1,\dots,g_6$ vanish up to the second derivative and only $g_0$ remains. In $g_0$, the terms containing $H_4$--$H_6$ are the only ones that survive, and they fix $p$, $n$ and $\chi$ at $\mu_H$ to the prescribed values $p_H(T)$, $n_H(T)$ and $\chi_H(T)$. At $T=T_L$ ($y = 0$), only $g_0$ is nonzero again and satisfies $g_0(\mu,0) = p_0(\mu)$. For $\mu = \mu_L$ the Hermite extension reduces to the desired form of Eqs.~\eqref{eq:pL}--\eqref{eq:chiL}.

In the Hermite extension, the six free parameters enter only at the $\mu=\mu_L$ slice, mostly influencing the behavior of the EOS at low chemical potentials. With the aim of varying $p(\mu,T)$ over a larger part of the domain and testing how much our results depend on the specific choice of the extension, we introduce a second model. This ansatz, which we refer to as the \textit{Bernstein extension}, uses the same parameter-independent part $g_0(\mu,T)$ [Eq.~\eqref{eq:g0}] as in the Hermite extension, but allows for 8 instead of 6 free parameters. Each parameter controls the deformation of the pressure surface in a different, localized range of $\mu$, shaped by one of the cubic Bernstein polynomials
\begin{equation}
B_k(x)=\binom{3}{k}\,x^k(1-x)^{3-k}\,,\qquad k=0,\dots,3 \, . 
\end{equation}
Together, these localized deformations span the range from $\mu_L$ up to roughly the middle of the $\mu$ interval, which gives the Bernstein extension more freedom in the $\mu$ direction than the Hermite extension. The basis functions in this case are chosen to be products of the powers $T^2,T^3$ with the functions $(1-x)^3 B_k(x)$, $k=0,\dots,3$, such that all $g_i$ vanish at $T=0$ and, up to second derivatives, at $\mu_H$. They can be compactly expressed as
\begin{equation}
\label{eq:gi_bernstein}
g_{4m+k+1}(\mu,T)=\frac{T^{m+2}}{T_H^m}(1-x)^3 B_k(x)\,,
\end{equation}
where we restrict to $m=0,1$ and $k=0,\ldots,3$. Note that the Bernstein extension contains the Hermite extension: $H_1$, $H_2$, and $H_3$ are products of $(1-x)^3$ and polynomials of at most second degree, and can therefore be written as linear combinations of the functions $(1-x)^3 B_k(x)$.

We note that, while the Hermite and Bernstein extensions differ substantially in their dependence on the chemical potential, both employ the same $T^2$ and $T^3$ structures for the free temperature dependence.
The comparison between the two parametrizations therefore primarily probes the functional uncertainty in the $\mu$ direction and does not provide an independent test of the assumed temperature dependence.
This should not be seen as a restriction of our approach since additional powers of $T$, or more general temperature-dependent functions, can be incorporated straightforwardly by enlarging the set of deformation functions $g_i$ in Eq.~\eqref{eq:lift}. A systematic exploration of this additional functional freedom is left for future work.

In general, once an ansatz for the $g_i$ is determined, pressure models only differ in the free parameters $\vec{\theta}$. Since $\mathcal{A}_p$ depends linearly on $p$ and our ansatz in Eq.~\eqref{eq:lift} depends affinely on $\vec{\theta}$, we can express $\mathcal{A}_p(\mu,T) \rightarrow \mathcal{A}(\mu,T;\vec{\theta})$ also affinely in $\vec{\theta}$. We conclude this subsection by noting that, although Eq.~\eqref{eq:lift} can be generalized to arbitrarily flexible bases, it restricts us to a subset of all possible temperature extensions of a given cold EOS. In the following we will refer to this subset as
\begin{equation}
  \label{eq:philift}
    \varphi_{\text{ext.}} := \Big\{p = g_0 + \sum_{i=1}^{N} \theta_i \, g_i ~ \Big| \, \,p \in \varphi \Big\} \subset \varphi\, .
\end{equation}
$\varphi_{\text{ext.}}$ is therefore a lower-dimensional slice of $\varphi$
and, as the intersection of $\varphi$ with an affine subspace, also convex.
Moreover, it is bounded: stability requires the number density to increase
with $\mu$, so that it always lies between zero and its fixed pQCD value
$n_H(T)$. Since the pressure at $\mu_H$ is fixed as well, the pressure is
bounded everywhere in $\mathcal{D}$.

\subsection{First-order phase transitions}
\label{sec:PT}

The temperature extension discussed so far can be applied also in the presence of a cold EOS with a first-order phase transition. To that end, we modify the single-phase construction of the cold EOS discussed in Sec.~\ref{sec:bc} by sampling the piecewise-linear segments of $c_s^2$ from both $\mu_L$ and $\mu_H$ independently and deliberately not matching the segments somewhere in the intermediate densities. More specifically, starting independently from the low- and high-density boundary conditions, we compute $p$ and $n$ towards the interior, allowing for a discontinuity $\Delta n$ in the number density at $\mu=\mu_{\rm PT}$ arising from the difference in the slopes of the two pressure branches at their intersection. The transition chemical potential $\mu_{\rm PT}$ is defined by $p_{0,A}(\mu_{\rm PT})=p_{0,B}(\mu_{\rm PT})$, with phase $A$ being thermodynamically preferred for $\mu<\mu_{\rm PT}$ and phase $B$ for $\mu>\mu_{\rm PT}$. The cold EOSs $p_{0,A}(\mu)$ and $p_{0,B}(\mu)$ can then be extended to finite $T$ separately for each phase, i.e., independently of one another, by applying any temperature extension of the form in Sec.~\ref{sec:lift} to each of them in their respective regime. Inside the mixed phase associated with the coexistence line $\mu_{\rm PT}(T)$, we assume a linear mixing of the densities $q\in\{n,s,e\}$
\begin{equation}\label{eq:mix}
    q_{\rm m}=(1-\alpha)\, q_A+\alpha\, q_B\,,
\end{equation}
where $\alpha\in[0, 1]$ denotes the volume fraction of phase $B$, and all thermodynamic quantities of phases $A$ and $B$ are evaluated along the coexistence line. In the following, the subscript ${\rm m}$ denotes quantities in the mixed phase, with the average number density denoted simply by $n := n_{\rm m}$. We use $(n,T)$ as independent thermodynamic variables in the mixed phase, such that $\partial_n$ and $\partial_T$ denote partial derivatives at fixed $T$ and $n$, respectively.

Attention needs to be paid to the sound speeds in the mixed phase. In the Maxwell construction, the pressure is independent of the average density at fixed $T$, since $p_{\rm m}(n,T)=p_{\rm PT}(T)$. Therefore, the isothermal sound speed is identically zero in the mixed phase, provided $\partial_n e_{\rm m}\neq0$,
\begin{equation}
c_{T,{\rm m}}^2:=\left(\frac{\partial p_{\rm m}}{\partial e_{\rm m}}\right)_T=\frac{\partial_n p_{\rm m}}{\partial_n e_{\rm m}}=0\,.
\end{equation}
On the other hand, because variations at fixed entropy per baryon generally change the temperature, the adiabatic sound speed can have a different behavior. Defining
\begin{equation}
\sigma_{\rm m}(n,T):=\frac{s_{\rm m}(n,T)}{n}\,,
\end{equation}
the condition $\mathrm{d}\sigma_{\rm m}=0$ determines the temperature variation along an adiabat. Since $p_{\rm m}(n,T)=p_{\rm PT}(T)$, the pressure changes along an adiabat only through the induced change of $T$. Thus,
\begin{equation}
c_{s,{\rm m}}^2:=\left(\frac{\partial p_{\rm m}}{\partial e_{\rm m}}\right)_\sigma
=\frac{\left(\mathrm{d}p_{\rm m}/\mathrm{d}n\right)_\sigma}
{\left(\mathrm{d}e_{\rm m}/\mathrm{d}n\right)_\sigma}
=\frac{\displaystyle p_{\rm PT}'
\left(\mathrm{d}T/\mathrm{d}n\right)_\sigma}
{\displaystyle
\left(\mathrm{d}e_{\rm m}/\mathrm{d}n\right)_\sigma}\,,
\end{equation}
where $p_{\rm PT}'=\mathrm{d}p_{\rm PT}/\mathrm{d}T$ and the total derivative of the energy density along an adiabat is
\begin{equation}
\left(\frac{\mathrm{d}e_{\rm m}}{\mathrm{d}n}\right)_\sigma
=\left(\frac{\partial e_{\rm m}}{\partial n}\right)_T
+\left(\frac{\partial e_{\rm m}}{\partial T}\right)_n
\left(\frac{\mathrm{d}T}{\mathrm{d}n}\right)_\sigma\,.
\end{equation}
The temperature variation follows from $\mathrm{d}\sigma_{\rm m}=0$,
\begin{equation}
\left(\frac{\mathrm{d}T}{\mathrm{d}n}\right)_\sigma
=-\frac{\left(\partial_n\sigma_{\rm m}\right)_T}
{\left(\partial_T\sigma_{\rm m}\right)_n}
=\frac{s_{\rm m}-n\left(\partial_n s_{\rm m}\right)_T}
{n\left(\partial_T s_{\rm m}\right)_n}\,.
\end{equation}
Stated differently, although the pressure is constant at fixed $T$, an adiabatic compression generally changes the temperature, and therefore the coexistence pressure $p_{\rm PT}(T)$, so that the adiabatic sound speed need not vanish in the mixed phase.

Putting everything together we express the adiabatic sound speed in the mixed phase as 
\begin{equation}
\label{eq:cs2mix}
c_{s,{\rm m}}^2=\frac{p_{\rm PT}'\left(s_{\rm m}-n\partial_n s_{\rm m}\right)}{n\partial_n e_{\rm m}\partial_T s_{\rm m}+\partial_T e_{\rm m}\left(s_{\rm m}-n\partial_n s_{\rm m}\right)}\,,
\end{equation}
which can be expressed entirely in terms of the phase boundaries and their derivatives by the following substitutions
\begin{equation}
\begin{aligned}
    \partial_n q_{\rm m} &= \frac{q_B-q_A}{n_B-n_A}\,,\\[1ex]
    \partial_T q_{\rm m} &= (1-\alpha)\,q_A'+\alpha\, q_B'+\alpha'\,(q_B-q_A)\,,
\end{aligned}
\end{equation}
where $q\in\{s, e\}$ and primes on quantities of the pure phases denote total temperature derivatives along the coexistence line. Furthermore, $\alpha = (n-n_A)/(n_B-n_A)$ is the volume fraction and $\alpha' := (\partial_T\alpha)_n =-[(1-\alpha)n_A'+\alpha n_B']/(n_B-n_A)$ is its temperature derivative at fixed $n$.

In the zero-temperature limit, the mixed-phase expression simplifies further. Assuming a vanishing ground-state entropy in both phases, $s_A(0)=s_B(0)=0$, the mixed phase also has $s_{\rm m}(n, 0)=0$ and hence $\sigma_{\rm m}=0$. The zero-temperature mixed phase therefore constitutes an isentrope with $\sigma_{\rm m}=0$. Since the Maxwell construction gives $p_{\rm m}(n, 0)=p_{\rm PT}(0)$ independently of the average density, one obtains
\begin{equation}
    \left.\frac{\partial p_{\rm m}}{\partial n}\right|_{T=0}=0\,.
\end{equation}
On the other hand, the energy density changes linearly across the mixed
phase
\begin{equation}
    \left.\frac{\partial e_{\rm m}}{\partial n}\right|_{T=0}
    =\frac{e_B(0)-e_A(0)}{n_B(0)-n_A(0)}
    =\frac{\Delta e(0)}{\Delta n(0)}
    =\mu_{\rm PT}(0)\,,
\end{equation}
where we used $\Delta e(0)=\mu_{\rm PT}(0)\Delta n(0)$. Therefore the adiabatic sound speed vanishes in the Maxwell mixed phase at zero temperature,
\begin{equation}
\left.c_{s,{\rm m}}^2\right|_{T=0}=\left.\frac{\partial_n p_{\rm m}}{\partial_n e_{\rm m}}\right|_{T=0}=0\,.
\end{equation}

\section{Constructing the extended equations of state}
\label{sec:method}

While the Hermite and Bernstein extensions defined in Sec.~\ref{sec:lift} satisfy the $T = 0$ and $\mu=\mu_H$ boundary conditions for any $\vec{\theta}$, it is not automatically guaranteed that there exists a $\vec{\theta}$ such that the additional constraints $\mathcal{A}(\mathcal{D};{\vec{\theta}}) \succ 0$ [Eq.~\eqref{eq:master}] and $n_L > 0$ [Eq.~\eqref{eq:npos}] are simultaneously satisfied in our domain $\mathcal{D}$. Even if such a $\vec{\theta}$ existed, finding it may not be trivial. In our approach, we recast this problem in terms of an LMI [see Eq.~\eqref{eq:phi}], which allows us to access the vast literature of optimization schemes capable of satisfying LMIs (see, e.g., \cite{Boyd1994, Vandenberghe1996, Boyd2004}). More specifically, we formulate the problem of finding a suitable $\vec{\theta}$ as a \textit{semidefinite program} (SDP), i.e., the maximization of a linear objective subject to LMIs and linear constraints. Discretizing $\mathcal{D}$ on a fine grid $(\mu_i,T_j)$, our problem reads
\begin{equation}\label{eq:sdp}
\begin{aligned}
    \max_{t,\,\vec{\theta}} \quad & t \\
    {\rm s.t.} \quad
    & \mathcal{A}(\mu_i,T_j;\vec{\theta}) \succeq t\,\mathds{1}
      && \forall\,(\mu_i,T_j)\,, \\
    {\rm and} \quad
    &  n_L(T_j;\vec{\theta}) > 0
      && \forall\,T_j\,,
\end{aligned}
\end{equation}
where the maximum of the variable $t$ is equal to the smallest eigenvalue of $\mathcal{A}(\mu_i,T_j;\vec{\theta})$ over all grid points and $\mathds{1}$ is the unit matrix.

Since positive definiteness of a matrix is equivalent to all its eigenvalues being positive, $t$ measures how far the EOS lies inside the stable and causal region. The positivity constraint of $n_L$ is a linear inequality in $\vec{\theta}$ and therefore keeps the problem an SDP which can be solved efficiently with established solvers such as \texttt{MOSEK}~\cite{mosek}, callable through the Python package \texttt{CVXPY}~\cite{diamond2016cvxpy, agrawal2018rewriting}. In this work, the routine explained in App.~\ref{app:SDP} was used. SDPs are well-defined in the sense that the solver is guaranteed to find the $\vec{\theta}$ that maximizes $t$. While it is not guaranteed that this $t$ is positive, a negative $t$ would indicate that the expansion in functions $g_i$ does not admit a stable and causal EOS compatible with the boundary conditions.

An important aspect of our approach is that the solution of the SDP only serves to find the first temperature extension and therefore only has to be done once. This is because the convexity of $\varphi$ allows for an easy sampling routine to generate valid EOSs from an already feasible $p$. In practice, starting from the SDP solution $p_{1} := p(\mu, T; \vec\theta_{\text{SDP}}) \in \varphi_{\text{ext.}}$, we generate a sequence of admissible EOSs: $p_{2}, p_3, p_4, \dots$ via a \textit{random walk} in $\varphi_{\text{ext.}}$ where each element is sampled through a random step from its predecessor. To perform the random walk at step $k$, we draw a perturbation $\delta \vec{\theta}_k$ of the parameter vector which treats each direction in $N$-dimensional space equally and compute the resulting perturbation $\delta p_k$ as
\begin{equation}
  \label{eq:deltap}
    \delta p_k = \sum_{j =1}^N \frac{\partial p_k}{\partial \theta_j}
    (\delta \theta_{j})_k=\sum_{j=1}^N g_j(\mu,T)(\delta \theta_{j})_k\,,
\end{equation}
where $(\delta \theta_j)_k$ is the $j$-th component of $\delta \vec{\theta}_k$. Next, we construct the chord that passes through $p_k$ in the direction dictated by $\delta \vec{\theta}_k$. The set of EOSs that sit on this line can then be parametrized with $\lambda \in \mathbb{R}$ as
\begin{equation}
  \label{eq:segment}
    p_\lambda := p_k + \lambda\, \delta p_k\, .
\end{equation}
Due to the convexity of $\varphi_{\text{ext.}}$, there exist $\lambda_{\text{min}}$ and $\lambda_{\text{max}}$ such that for all $\lambda \in (\lambda_{\min},\lambda_{\max})$, $p_\lambda$ stays in $\varphi$, defined as
\begin{equation}
  \label{eq:lambdamaxmin}
\begin{aligned}
    \lambda_{\max \,(\min)} &= \sup \,(\inf) \big\{ \lambda \in
    \mathbb{R} \;\big|\; p_\lambda \in \varphi \big\}\,. \\
\end{aligned}
\end{equation}
In each step, we compute $\lambda_{\min}$, $\lambda_{\max}$ numerically by checking whether $\mathcal{A}_p \succ 0$ or $n_L(T) > 0$ is violated somewhere on the grid $(\mu_i,T_j)$, and then draw
$\lambda_k$ uniformly from $(\lambda_{\min}, \lambda_{\max})$, so that
the subsequent EOS is given as
\begin{equation}\label{eq:pnew}
  p_{k+1} = p_k + \lambda_k\, \delta p_k \in \varphi_{\text{ext.}} \, .
\end{equation}

\begin{figure}[!t]
    \centering
        \includegraphics[width=0.43\textwidth]{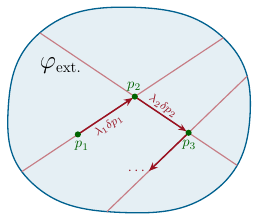}
        \caption{A two-dimensional diagram of the random walk in the space of extended EOSs $\varphi_{\rm ext.}$ defined in Eq.~\eqref{eq:philift}. Each point represents an admissible EOS. At every step, an isotropically distributed direction $\delta\vec{\theta}$ is sampled [Eq.~\eqref{eq:deltap}], defining a line through the current interior point parametrized by $\lambda\in\mathbb{R}$. The intersections of this line with the boundary of $\varphi_{\rm ext.}$ determine the allowed interval $(\lambda_{\min},\lambda_{\max})$ [Eq.~\eqref{eq:lambdamaxmin}], and sampling $\lambda$ within this interval yields the next admissible EOS. Since both positive and negative values of $\lambda$ are allowed, no restriction to inward-pointing directions is required; in the numerical implementation a small safety margin keeps the walk strictly inside the admissible region.}
        \label{fig:mcmc}
\end{figure}

Since $p_{k+1}$ depends only on $p_k$ and on the random quantities $\delta p_k$ and $\lambda_k$, the sequence $\{p_k\}$ is a Markov chain on $\varphi_{\text{ext.}}$. With isotropically distributed directions $\delta\vec\theta_k$ and $\lambda_k$ drawn uniformly from $(\lambda_{\min},\lambda_{\max})$, this procedure is the hit-and-run algorithm~\cite{Smith1984} where the distribution of the $p_k$ converges to the uniform distribution on $\varphi_{\text{ext.}}$ from any interior starting point~\cite{Lovasz1999,LovaszVempala2006}. Consequently, the walk comes arbitrarily close to every $\vec\theta$, and, since $p$ depends affinely on $\vec\theta$, to every $p\in\varphi_{\text{ext.}}$, after a sufficiently long random walk (see Fig.~\ref{fig:mcmc} for a representative diagram in two dimensions). The random walk is numerically much faster than solving the SDP which, as discussed, is only solved once. Furthermore, since the constraints of Eq.~\eqref{eq:sdp} are enforced only at the grid points $(\mu_i,T_j)$, it is possible that a constraint is violated between grid points. To remedy this, all solutions of the SDP are checked on an even finer grid on which the random walk is then also performed with a small safety margin $\mathcal{A}_p \succeq \varepsilon\,\mathds{1}$ with $\varepsilon = 10^{-4}$.

\subsection{Bayesian analysis}
\label{sec:bayesian}

To quantify the compatibility of the generated EOSs with microscopic theory and astrophysical observations, we perform a Bayesian analysis analogous to that of Ref.~\cite{Blomqvist:2025cxe}. In essence, each sampled EOS is determined by the underlying cold-EOS realization, the finite-temperature boundary data, and the pQCD renormalization-scale parameter $X$. Since the SDP construction and subsequent random walk generate only EOSs that satisfy the imposed boundary conditions as well as thermodynamic stability and causality, these requirements are encoded directly in the support of the induced EOS prior. The pQCD uncertainty is likewise incorporated by sampling $X$ and imposing the corresponding high-density boundary conditions exactly. The posterior weight of an accepted EOS, given the combined microscopic and observational input $d$, is therefore
\begin{equation}
P({\rm EOS}|d)\propto\mathcal L_{\chi{\rm EFT}}({\rm
  EOS})\,\mathcal L_{\rm obs}({\rm EOS})\,,
\label{eq:posterior}
\end{equation}
where the ensemble of EOSs generated by the parametrization, SDP construction, and random-walk sampling defines the underlying prior distribution. The likelihood is split into a microscopic-theory contribution, $\mathcal L_{\chi{\rm EFT}}$, and an observational contribution, $\mathcal L_{\rm obs}$, which we assume to be statistically independent and discuss separately below. We note that the astrophysical likelihoods depend exclusively on the $T=0$ EOS and are therefore identical for all temperature extensions of a given cold EOS. In contrast, the finite-temperature $\chi$EFT likelihood directly constrains the thermal boundary coefficients introduced in Eqs.~\eqref{eq:pL}--\eqref{eq:chiL}.

\subsubsection{Chiral effective-field theory}
\label{sec:bayes_chieft}

At zero temperature, we employ a Gaussian $\chi$EFT likelihood based on the N3LO calculation of Ref.~\cite{Keller:2022crb}. To further constrain the temperature extensions, we use the results of Ref.~\cite{Keller:2022crb}, which provides $\chi$EFT calculations of asymmetric nuclear matter up to $T=20~{\rm MeV}$ and determines the proton fraction in beta equilibrium at $T=0,10,$ and $20~{\rm MeV}$. We therefore factorize the low-density likelihood into three temperature slices
\begin{equation}
 \mathcal L_{\chi{\rm EFT}} = \mathcal L_{\chi{\rm EFT}}^{(0)}\, \mathcal
 L_{\chi{\rm EFT}}^{(10)}\, \mathcal L_{\chi{\rm EFT}}^{(20)} \,.
\label{eq:chieft-total}
\end{equation}
The $T=0$ contribution is evaluated using the cold $\chi$EFT likelihood referenced above, while the $T=10$ and $20~{\rm MeV}$ contributions provide approximate constraints on the temperature-pressure surface~\footnote{The finite-temperature likelihoods used here are approximate reconstructions of the results of Ref.~\cite{Keller:2022crb}. Numerical beta-equilibrium predictions together with their correlated likelihoods or Gaussian-process emulators can be incorporated directly without modifying the EOS construction once they become publicly available.}. In this way, the $T=0$ likelihood constrains the sampled cold EOSs, whereas the $T=10$ and $20~{\rm MeV}$ slices constrain the free coefficients $\vec{\theta}$ that affect the low-density finite-temperature boundary. No likelihood is imposed above $T=20~{\rm MeV}$.

\subsubsection{Astrophysical observations}
\label{sec:bayes_obs}

The astrophysical likelihood is implemented analogously to Ref.~\cite{Blomqvist:2025cxe}. We refer to its Appendix for a detailed description of the individual measurements and summarize here only the constraints entering our analysis. In essence, the observational constraints consist of radio mass measurements, tidal-deformability information from the binary-neutron-star merger GW170817, and simultaneous mass--radius constraints inferred from X-ray observations.

For each EOS, we assume a flat prior in stellar mass,
\begin{equation}
\pi(M)=\text{const.}\,, \qquad M_{\rm min}\leq M\leq
M_{\rm max}\,,
\end{equation}
identical for all EOSs. $M_{\rm max}$ denotes the maximum mass supported by the EOS and we set $M_{\rm min}=0.5\,M_\odot$. For a radio mass measurement with likelihood $\mathcal L_j^{M}(M)$, the corresponding EOS likelihood is
\begin{equation}
 \mathcal L_{M,j}({\rm EOS}) = \int_{M_{\rm min}}^{M_{\rm max}}
 \mathrm{d}M\,\pi(M)\, \mathcal L_j^{M}(M)\,,
\end{equation}
and the total radio likelihood is $\mathcal L_{\rm Mass}=\prod_j\mathcal L_{M,j}$. For an X-ray source with a two-dimensional mass--radius likelihood $\mathcal L_j^{\text{X}}(M,R)$, the EOS predicts a  stable relation $R=R(M;{\rm EOS})$. We therefore evaluate
\begin{equation}
 \mathcal L_{\text{X},j}({\rm EOS}) = \int_{M_{\rm min}}^{M_{\rm max}}
 \mathrm{d}M\,\pi(M)\, \mathcal L_j^{\text{X}} \!\left[M,R(M;{\rm EOS})\right]\,,
\label{eq:xray-like}
\end{equation}
and the corresponding total likelihood is $\mathcal L_{\rm X-ray} = \prod_j\mathcal L_{\text{X},j}$. Similarly, the EOS determines a unique tidal-deformability relation $\Lambda=\Lambda(M;{\rm EOS})$. For GW170817, the likelihood is evaluated along this relation and marginalized over the component masses
\begin{equation}
\begin{split}
 \mathcal L_{\Lambda}{}&({\rm EOS})= \int
 \mathrm{d}M_1\,\mathrm{d}M_2\,\pi(M_1) \pi(M_2)\\ &\times \mathcal L_{\rm GW}\left[M_1,M_2,
   \Lambda(M_1;{\rm EOS}),\Lambda(M_2;{\rm EOS})\right]\,.
\end{split}
\label{eq:gw-like}
\end{equation}

For reference, we summarize the observational data set, which is the same as that employed in Ref.~\cite{Blomqvist:2025cxe}. The radio constraint includes PSR~J1614$-$2230~\cite{NANOGrav:2017wvv, Fonseca:2016tux, Demorest:2010bx}. The NICER mass--radius measurements comprise PSR~J0030+0451~\cite{Miller:2019cac, Riley:2019yda}, PSR~J0740+6620~\cite{Fonseca:2021wxt, Miller:2021qha, Riley:2021pdl}, PSR~J0437$-$4715~\cite{Choudhury:2024xbk}, and PSR~J0614$-$3329~\cite{Mauviard:2025dmd}. We additionally include the qLMXB systems M13~\cite{Shaw:2018wxh}, M28, M30, $\omega$~Cen, NGC~6304, NGC~6397, 47~Tuc~X5 and 47~Tuc~X7~\cite{Steiner:2017vmg}, together with the X-ray bursters 4U~1702$-$429~\cite{Nattila:2017wtj}, 4U~1724$-$307, and SAX~J1810.8$-$260~\cite{Nattila:2015jra}. Finally, the gravitational-wave likelihood is obtained from GW170817~\cite{LIGOScientific:2018hze}. We refer to Ref.~\cite{Annala:2023cwx} for a detailed summary of the corresponding inference methodology~\footnote{An updated analysis of PSR~J0030+0451 appeared recently~\cite{Kini:2026rjx}, but was not included in the present analysis.}.

\section{Properties of the extended equations of state}
\label{sec:results}

As a first application of the methodology illustrated above, we have extended $10^4$ cold EOSs up to $T_{H}=100\,{\rm MeV}$ using the Hermite and Bernstein extension models defined in Sec.~\ref{sec:lift}. For every cold EOS, we generate $10^5$ temperature extensions (see App.~\ref{sec:convergence} for a convergence study) yielding $10^9$ different EOSs and we do this for both extension models. More specifically, we first compute a large ensemble of cold EOSs as explained in Sec.~\ref{sec:bc} and analyze their compatibility with the known astrophysical and $\chi$EFT data by using the Bayesian framework illustrated in Sec.~\ref{sec:bayesian}. For the temperature extension, we consider only cold EOSs from that ensemble that satisfy $\mathcal{L}/\mathcal{L}_{\max} \geq 10^{-4}$, where $\mathcal{L}_{\max}$ is the largest of all likelihoods $\mathcal{L}$ computed, which still leaves us with $\sim 3 \times 10^4$ cold EOSs. Starting from the cold EOSs with the highest likelihood, we first solve the SDP [Eq.~\eqref{eq:sdp}] and obtain an initial temperature extension. The remaining $10^5-1$ extensions of that cold EOS are then computed by the random-walk procedure [Eq.~\eqref{eq:pnew}, Fig.~\ref{fig:mcmc}]. Once the random walk is completed, the next cold EOS is extended in the same fashion and the whole procedure is continued until $10^4$ cold EOSs are successfully extended. We first perform this procedure with the Hermite extension and then apply the Bernstein extension to the same $10^4$ cold EOSs. This is always possible, because the Bernstein extension contains the Hermite extension (see Sec.~\ref{sec:lift}). Not every cold EOS allows for a temperature extension using the two extension models we use: approximately $65.6\%$ of the $\sim 3 \times 10^4$ cold EOSs are extendable with the Hermite extension and $68.7\%$ with the Bernstein extension. The latter is capable of extending all cold EOSs that are extendable with the Hermite extension, plus an additional $\sim 3\%$, which do not enter our comparison. We expect that the cold EOSs for which no temperature extension was found would still admit a temperature extension with a different extension model. In what follows, we discuss separately the properties of EOSs that either describe only a single phase or exhibit a phase transition.

\begin{figure*}[!t]
    \centering
    \includegraphics[width=\textwidth]{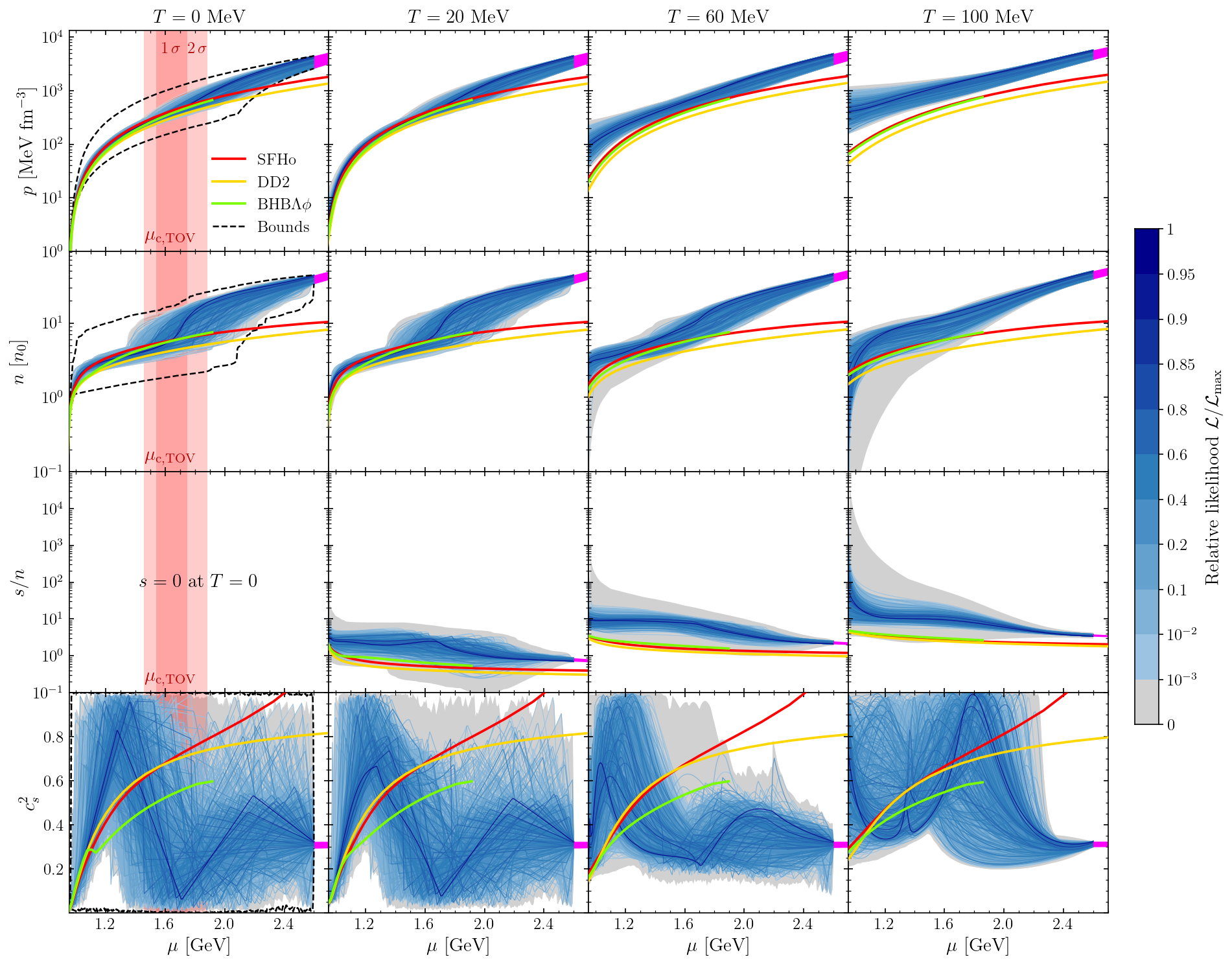}
      \caption{Shown from the top, the different rows report the pressure $p$, the number density $n$, the entropy per baryon $s/n$, and the speed of sound squared $c^2_s$ as a function of the chemical potential $\mu$, for all $10^9$ EOSs extended with the Hermite ansatz. The different columns report instead the distributions at $T = 0, 20, 60, 100~\rm MeV$ and a colormap is used to indicate the likelihood of each EOS. At $T= 0$, we show $10^4$ cold EOSs and compute $10^5$ temperature extensions for each of them, visible in the $T>0$ panels. Furthermore, shown with vertical red shading are the $1$--$2\,\sigma$ regions of the central chemical potential $\mu_{c,\text{TOV}}$ of the maximum-mass star of each EOS. The magenta bands depict the pQCD EOS from Ref.~\cite{Kurkela:2016was}, while the red, yellow, and green solid lines report the behavior of the SFHo, DD2, and BHB$\Lambda \phi$ EOSs, respectively.} 
    \label{fig:panel_hermite}
\end{figure*}

\begin{figure*}[!t]
    \centering
    \includegraphics[width=\textwidth]{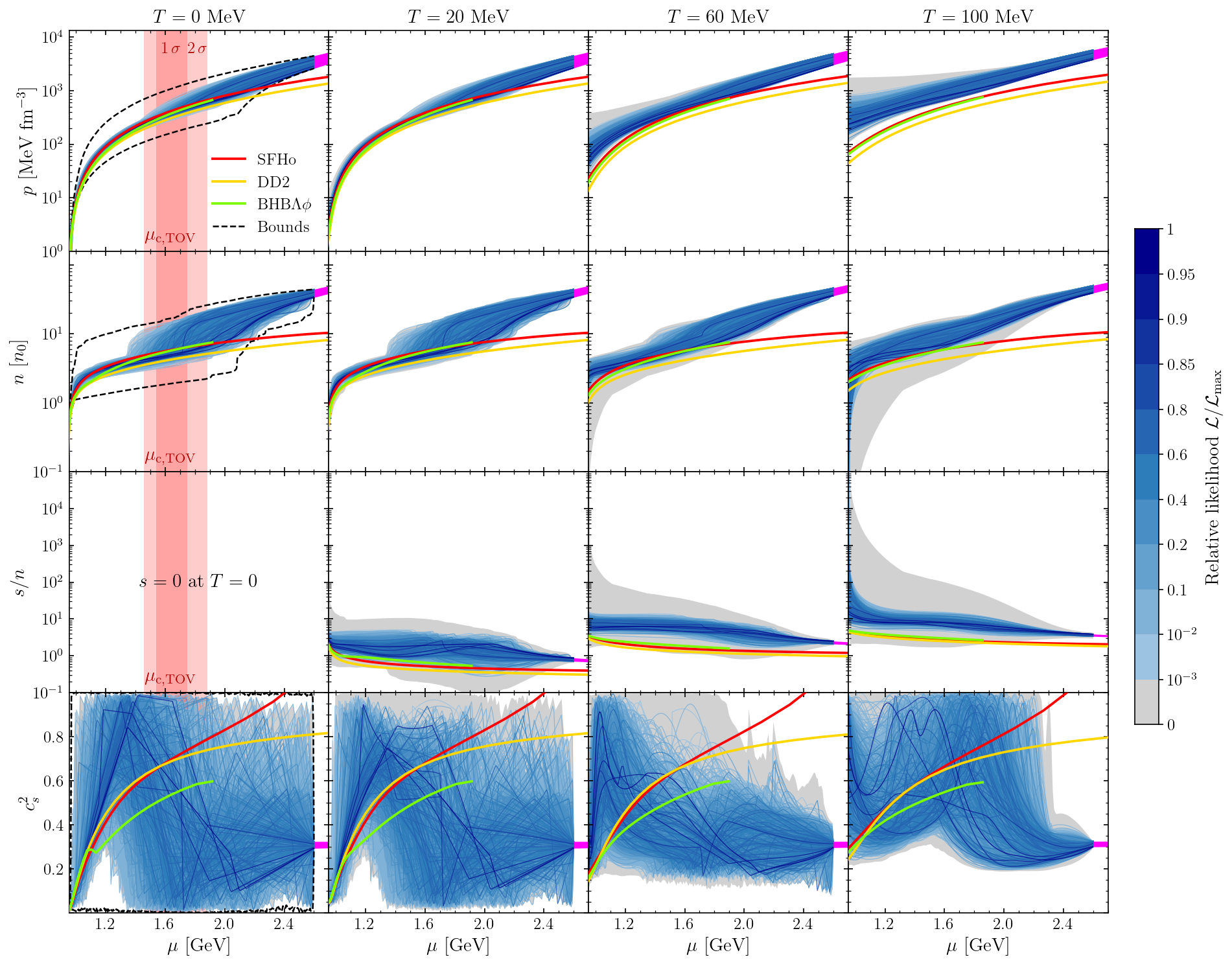}
      \caption{The same as in Fig.~\ref{fig:panel_hermite} but for the Bernstein ansatz.}
    \label{fig:panel_bernstein}
\end{figure*}

\subsection{Single-phase equations of state}

\label{sec:hermitelift}

In Fig.~\ref{fig:panel_hermite} we show the pressure, number density, entropy per baryon, and adiabatic speed of sound of an ensemble of $10^9$ temperature-extended EOSs using the Hermite extension for four temperature slices, with the largest one at $T_H = 100\,{\rm MeV}$. At $T=0$ we also report with red-shaded areas the $1$--$2\,\sigma$ intervals of the central chemical potential relative to the maximum-mass stellar model, $\mu_{c,\text{TOV}}$; hence, EOSs on the right of the red-shaded areas cannot be probed via neutron-star observations. For each column, the color of various EOSs reflects the corresponding compatibility with the astrophysical and theoretical input discussed in Sec.~\ref{sec:bayesian}. 
As a reference, we also show the beta-equilibrium slices of SFHo~\cite{Moller:1996uf,Steiner:2012rk}, the Hempel--Schaffner-Bielich (HS) EOS~\cite{Hempel:2009mc} with DD2 relativistic mean-field interactions~\cite{Typel:2009sy}, and the BHB$\Lambda\phi$ EOS~\cite{Banik:2014qja}, all taken from the CompOSE database~\cite{Typel:2013rza,CompOSECoreTeam:2022ddl}, with the sound speed evaluated along the corresponding beta-equilibrium surface.

When looking at Fig.~\ref{fig:panel_hermite}, and starting from the behavior of the pressure (top row), it is reassuring that at zero and low temperatures, the tabulated EOSs routinely used in numerical simulations are fully compatible with the bounds of the Hermite extension and actually fall in regions of high likelihood.
On the other hand, as the temperature increases, some of the tabulated EOSs move out of the region populated by the highest-likelihood extensions.
In particular, at $T=100\,{\rm MeV}$, which is admittedly higher than what is normally reached in binary-neutron-star mergers~(see, e.g.,~\cite{Perego:2019adq,Most2022e}), some of them lie predominantly in regions with $\mathcal{L}/\mathcal{L}_{\max}\lesssim10^{-3}$.
A similar behavior, though less pronounced, is found for the number density.
This apparent discrepancy, however, should not be interpreted as a direct tension with theoretical or observational constraints at $T=100\,{\rm MeV}$, since no finite-temperature likelihood is imposed above $T=20\,{\rm MeV}$ and both parametrizations considered here employ the same restricted $T^2$-$T^3$ dependence for their free thermal deformations.
Part of the difference from the tabulated EOSs at high temperature may therefore reflect the assumed functional form of the temperature extension.
Furthermore, at low chemical potentials the distribution of the number density broadens with increasing temperature, with a similar but less pronounced effect visible for the pressure, because the free contributions along the $\mu=\mu_L$ slice scale as $T^2$ and $T^3$ [Eq.~\eqref{eq:nL}] and therefore fan out towards larger temperatures.

\begin{figure*}
    \centering
    \includegraphics[width=\textwidth]{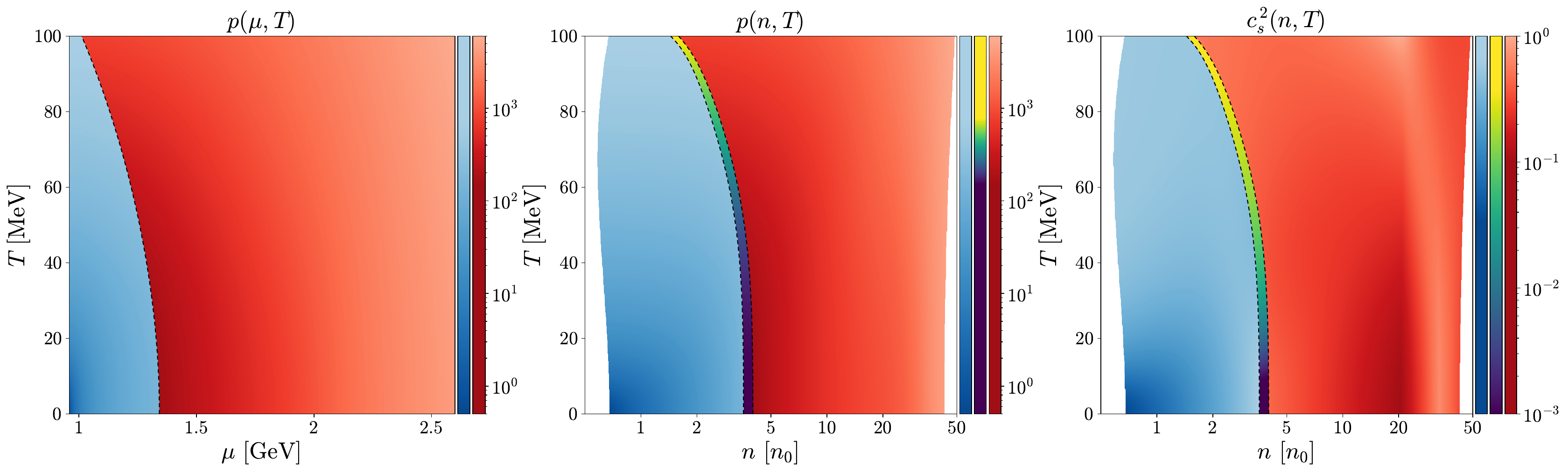}
    \caption{Representative $T$-extended EOS containing a first-order phase transition. Phase~A (low density) is shown with a blue colormap, phase~B (high density) in red, and the mixed phase with a green colormap. The dashed black lines mark the boundaries of the mixed phase. From left to right the different panels show respectively $p(\mu,T)$ (the coexistence line $\mu_{\rm PT}(T)$ is indicated by a single dashed line), $p(n,T)$, and $c_s^2(n,T)$. }
    \label{fig:PT}
\end{figure*}

When looking at the speed of sound (bottom row), which by construction is piecewise linear at $T = 0$, it clearly becomes increasingly smoothed out with rising temperature and develops features independent of the $T=0$ slice. Indeed, the fact that a piecewise linear $c_s^2$ construction allows a smooth extension to finite $T$ in the first place is an interesting observation and shows the versatility of the method. While all our $c_s^2$ match to the conformal limit of $\sim 1/3$ dictated by the pQCD EOS across all temperatures, some of them exhibit large peaks shortly before $\mu_H$ up to $T \lesssim 60\,{\rm MeV}$, causing them to drop almost vertically. This is a well-known artifact of the sampling procedure, which apparently persists to high $T$ and which we have chosen not to remove artificially. With increasing temperature, most of the high-likelihood EOSs for the sound speed develop a second peak at $\mu \approx 1.7$~GeV. Tracing it back to $T=0$ might suggest that it originates from a second peak in $c_s^2$ already present in the cold EOS. In fact, while the direct contribution of the cold EOS to $p$, $n$, $\chi$ and $s$ vanishes for $T\rightarrow T_H$ [see Eq.~\eqref{eq:g0}], it still enters $c_s^2$ through $\partial_T s$, because the second temperature derivative of the damping factor $(1-y^2)^2$ does not vanish at $T_H$. The data in Fig.~\ref{fig:panel_hermite} does not allow us to pinpoint the exact origin of this additional maximum, which cannot be constrained by astronomical observations of neutron stars.

In Fig.~\ref{fig:panel_bernstein} we show the same $10^4$ cold EOSs used in Fig.~\ref{fig:panel_hermite} when extended in temperature using the Bernstein extension. As expected, the behavior of the EOS ensemble is very similar to that found with the Hermite extension, but not identical. In particular, while the adiabatic sound speed also shows a slight gap at $\mu \approx 1.5$ GeV, there is no clear clustering of high-likelihood solutions with a second peak visible at $T = 100\,{\rm MeV}$, showing that this feature is sensitive to the chosen extension. Furthermore, it does not come as a surprise that the Bernstein extension has a larger envelope for all thermodynamic variables and explores a larger part of the space of solutions than the Hermite ensemble. In fact, as discussed in Sec.~\ref{sec:lift}, the Hermite extension is contained in the Bernstein extension, so that the former ensemble is contained in the latter.

\subsection{Equations of state with a first-order phase transition}
\label{sec:twophase}

As a representative example, we next present $10^3$ temperature-extended EOSs that have been derived from a single cold EOS having a first-order phase transition. More specifically, using the construction of Sec.~\ref{sec:PT}, we selected a cold EOS whose high-density phase supports a stable stellar core in agreement with the $2\,M_\odot$ constraint and the other observational constraints of Sec.~\ref{sec:bayes_obs}. Each phase is extended in temperature independently using the Hermite extension and following the procedure already discussed in Sec.~\ref{sec:method}. The coexistence line $\mu_{\rm PT}(T)$ follows from the equality of the two pressures, $p_A(\mu_{\rm PT}(T),T) = p_B(\mu_{\rm PT}(T),T)$. Motivated by the assumption that the first-order phase transition terminates at a critical endpoint located at $\mu_{\rm CEP}<\mu_{\rm PT}(0)$, we require our solutions to satisfy
\begin{equation}
  \frac{\text{d} \Delta n(T)}{\text{d}T} < 0\,, \qquad \frac{\text{d}
    \mu_{\rm PT}(T)}{\text{d}T} < 0\,,
\end{equation}
for $T>0$, with $\Delta n(T) := n_B(\mu_{\rm PT}(T),T)-n_A(\mu_{\rm PT}(T),T)$. By the Clausius--Clapeyron relation, $\text{d}\mu_{\rm PT}/\text{d}T=-\Delta s/\Delta n$, the second condition is equivalent to $\Delta s>0$, i.e., the high-density phase carries the larger entropy density; solutions violating either condition are discarded.

\begin{figure}
    \centering
    \includegraphics[width=0.96\columnwidth]{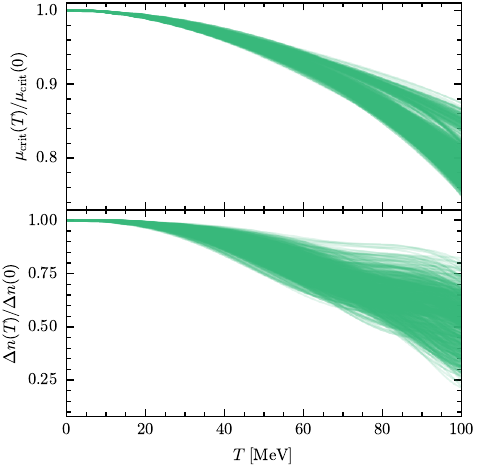}
    \caption{Various temperature extensions of the same cold EOS. The top plot reports the behavior of the coexistence line $\mu_{\rm PT}(T)$ when normalized to its zero-temperature value, while the bottom plot shows the variation of the density jump $\Delta n$ as a function of $T$ when normalized to its zero-temperature value. }
    \label{fig:PTensemble}
\end{figure}

Figure~\ref{fig:PT} first shows a representative solution in terms of $p(\mu,T)$ (left panel), $p(n,T)$ (middle panel), and $c_s^2(n,T)$ (right panel). The dashed line in the pressure map marks the coexistence line $\mu_{\rm PT}(T)$, which appears as the mixed-phase region (shown in a separate colormap and bounded by the dashed lines) in the $(n,T)$ representation. With increasing temperature this region narrows and moves to lower densities: it extends from $n\approx3.6$ to $4.0\,n_s$ at $T=0$ to $n\approx1.4$ to $1.6\,n_s$ at $T=100\,{\rm MeV}$, i.e., its width shrinks as required by the conditions above. Inside the mixed phase, the adiabatic speed of sound, computed from Eq.~\eqref{eq:cs2mix}, is much smaller than in the two pure phases at low temperatures: it vanishes at $T=0$, reaches only $c_s^2\approx0.06$ at $T=40\,{\rm MeV}$ (compared to $c_s^2\gtrsim0.2$ in the pure phases), and grows monotonically with $T$ to $c_s^2\approx0.38$ at $T=100\,{\rm MeV}$, where it becomes comparable to the values in the pure phases. This is a direct consequence of the Maxwell construction. Finally, Fig.~\ref{fig:PTensemble} shows $\mu_{\rm PT}(T)$ and $\Delta n(T)$, normalized to their zero-temperature values, for $10^3$ extensions of the same cold EOS. While the monotonic decrease of both quantities is enforced by construction, the actual amount is not: at $T=100\,{\rm MeV}$, $\mu_{\rm PT}$ has dropped by roughly $12$--$25\%$ (median $\approx21\%$) and $\Delta n$ to between about $20\%$ and $80\%$ of its zero-temperature value (median $\approx54\%$).

\section{Summary}
\label{sec:summary}

We have presented a model-agnostic framework to introduce a temperature dependence in cold and beta-equilibrated dense-matter EOSs. The framework preserves thermodynamic stability and causality, and incorporates theory input from $\chi$EFT and pQCD at low and high densities, respectively. A central insight of our analysis is that thermodynamic stability and causality can be elegantly expressed via the positive definiteness of a single matrix $\mathcal A_p$ that depends linearly on the pressure $p$ and its derivatives. When imposed on a pressure surface, this condition becomes a linear matrix inequality and allows us to cast the search for admissible temperature extensions as a semidefinite program. Once a feasible solution is found, the convexity of the admissible set of pressure surfaces makes it possible to obtain other solutions by a random walk in the parameter space.

To demonstrate the effectiveness of the method, we consider two different possible parametrizations of the temperature extension. The first, or Hermite extension, is built from six parameters that primarily control the temperature behavior near the low-density boundary, while the second, or Bernstein extension, makes use of eight parameters for more general deformations over a wider range of chemical potentials.

From the sound-speed parametrized cold-EOS ensemble considered here, we find that approximately $65.6\%$ of the cold EOSs are extendable with the Hermite approach and $68.7\%$ with the Bernstein approach. Both this slightly higher success rate and the broader thermodynamic envelopes obtained with the Bernstein extension for the same cold EOSs show that the accessible region depends on the flexibility of the chosen set of basis functions. Consequently, failure to find a valid extension within a given set of parametrizing functions does not necessarily imply that the corresponding cold EOS does not have thermodynamically admissible temperature extensions. Despite these expected differences, the two constructions share several common features. Both allow the piecewise-linear cold sound-speed parametrizations to be extended smoothly in temperature while satisfying the thermodynamic stability and causality conditions throughout the full $(\mu,T)$ domain and matching exactly the prescribed pQCD boundary conditions. At low temperatures and densities, the resulting ensembles overlap well with commonly used tabulated nuclear physics EOSs. Furthermore, comparing the Hermite and Bernstein ensembles shows that the broad thermodynamic behavior imposed by the boundary conditions remains similar, while the detailed behavior at intermediate chemical potentials and high temperatures depends on the chosen extension.
This comparison provides an estimate of the dependence of the parametrized extension on the chemical-potential, while additional functional uncertainty remains associated with the restricted temperature dependence adopted here.

Because of its generality, the temperature extension presented here can be easily adapted to allow for EOSs admitting two distinct phases and hence a first-order phase transition. In this case, the low- and high-density phases are extended independently and subsequently matched through a Maxwell construction. Within the resulting mixed phase, the isothermal sound speed vanishes identically, whereas the adiabatic sound speed is in general nonzero at finite temperature and becomes vanishingly small in the cold limit. In the illustrative two-phase ensemble considered here, we additionally require the transition to weaken and shift towards lower chemical potentials with increasing temperature, while still allowing substantial freedom in both the size of the density discontinuity and the temperature dependence of the coexistence line. This demonstrates that even when the cold phase structure is fixed, its temperature extension remains only weakly constrained.

Because our temperature-extension approach relies on a specific ansatz for the pressure parametrization, the sampled space $\varphi_{\rm ext.}$ represents only a lower-dimensional subset of the full function space $\varphi$ of temperature-extended EOSs that are compatible with the prescribed boundary conditions. Furthermore, the finite-$T$ $\chi$EFT likelihoods employed here represent only an approximate reconstruction rather than the full correlated likelihood or Gaussian-process emulated version of Ref.~\cite{Keller:2022crb}. Finally, our construction is also restricted to beta-equilibrated matter described by a single chemical potential, starts above the regime of nonuniform nuclear matter and is limited to $T\leq 100\,\rm MeV$.

There are several natural future directions of our work. A first important step would be to replace the approximate finite-$T$ $\chi$EFT likelihood by correlated beta-equilibrium constraints~\cite{Keller:2022crb} once the corresponding information becomes available. A systematic exploration of the functional uncertainty will require increasing the number and variety of deformation functions and studying convergence as the accessible function space is progressively enlarged.
Another natural extension is to investigate the sensitivity of the resulting EOS ensemble to the recently completed N3LO cold pQCD pressure~\cite{Gorda:2026qhf,Karkkainen:2026yak,Abreu:2026jes} and to the choice of the high-density matching point $\mu_H$, including values larger than the $\mu_H=2.6,{\rm GeV}$ adopted here.
A fully consistent implementation at finite temperature will ultimately require the corresponding higher-order thermal pQCD information.
Alternative nonparametric approaches, such as Gaussian-process constructions~\cite{Gorda:2025aiu}, would also provide interesting routes towards eliminating the dependence on a prescribed finite-dimensional basis. Another natural extension would be to generalize the present prescription for first-order phase transitions to incorporate the nonanalytic behavior in the vicinity of a critical endpoint and the crossover at higher temperatures. This could be achieved by incorporating a mapping to the three-dimensional Ising universality class~\cite{Parotto:2018pwx,Kapusta:2022pny,Mroczek:2022oga,Gyure:2026stu} into the stability and causality framework developed in this work. On the application side, the construction of the agnostic set will be important to determine the statistical properties of proto-neutron stars, either when nonrotating or maximally spinning~\cite{Raduta_2020, Tsiopelas_2026} or for applications to neutron-star merger simulations. In this latter case, the construction also needs to be continued towards sub-saturation densities, including nonuniform nuclear matter and generalized beyond beta equilibrium to additional composition variables such as the electron fraction~\cite{Hempel:2009mc, Raithel:2019gws,Raithel:2021hye,Mroczek:2024sfp}. We plan to explore some of these aspects in future work.

\section{Acknowledgements}
\label{sec:acknowledgements}
We thank Tyler Gorda, Oleg Komoltsev, Aleksi Kurkela, and Aleksi Vuorinen for useful discussions, as well as Keneth Miler for support in running the computations on the local cluster Calea. S.A. acknowledges support from the DFG through the CRC-TR 211 ``Strong-interaction matter under extreme conditions'' (project number 315477589). Support comes from the ERC Advanced Grant ``JETSET: Launching, propagation and emission of relativistic jets from binary mergers and across mass scales'' (grant no. 884631). LR also acknowledges the Walter Greiner Gesellschaft zur F\"orderung der physikalischen Grundlagenforschung e.V. through the Carl W. Fueck Laureatus Chair.
\texttt{ChatGPT~5.2} was used to assist with the design of plotting scripts and to provide enhanced spelling and grammar checking.

\appendix

\section{Reduction to a single chemical potential}\label{app:single-mu}

In the main text, we express the EOS as a function of only one chemical potential $\mu$ and the temperature $T$. Realistic neutron-star matter, however, can depend on more than one chemical potential. In this appendix we show how imposing beta equilibrium and charge neutrality removes this extra dependence, and we identify which chemical potential the single variable $\mu$ corresponds to. For simplicity we derive the result at $T=0$, but will explain why the argument carries over unchanged to $T>0$. We start by summarizing how the zero-temperature EOS in beta equilibrium can be written as a one-parameter function of the neutron chemical potential. Consider a hadronic pressure
\begin{equation}\label{eq:app-ptilde}
\tilde p=\tilde p(\mu_B,\mu_I)\,,
\end{equation}
where $\mu_B$ and $\mu_I$ denote baryon and isospin chemical potentials. The corresponding densities are
\begin{equation}\label{eq:app-densities}
n_B=\left(\frac{\partial \tilde p}{\partial \mu_B}\right)_{\mu_I}\,,
\qquad
n_I=\left(\frac{\partial \tilde p}{\partial \mu_I}\right)_{\mu_B}\,,
\end{equation}
and the energy density is
\begin{equation}\label{eq:app-etilde}
\tilde e=-\tilde p+\mu_B n_B+\mu_I n_I \,.
\end{equation}
Writing
\begin{equation}\label{eq:app-nBnI}
n_B=n_n+n_p\,,
\qquad
n_I=\frac{1}{2}(n_p-n_n)\,,
\end{equation}
one has
\begin{equation}\label{eq:app-nn-np}
n_n=\frac{n_B}{2}-n_I\,,
\qquad
n_p=\frac{n_B}{2}+n_I \,.
\end{equation}

Including electrons with pressure $p_e(\mu_e)$ and density $n_e=\partial p_e/\partial\mu_e$, beta equilibrium gives
\begin{equation}\label{eq:app-beta}
\mu_n=\mu_p+\mu_e \,.
\end{equation}
With the above convention for $\mu_I$, this implies
\begin{equation}\label{eq:app-mue}
\mu_e=\mu_n-\mu_p=-\mu_I \,.
\end{equation}
Charge neutrality requires
\begin{equation}
n_e(-\mu_I)=n_p(\mu_B,\mu_I)
=\frac{n_B(\mu_B,\mu_I)}{2}+n_I(\mu_B,\mu_I)\,.
\label{eq:neutrality-hadronic}
\end{equation}
This equation determines $\mu_I=\mu_I(\mu_B)$, and hence $\mu_e=-\mu_I(\mu_B)$.

The pressure along the beta-equilibrated, charge-neutral trajectory is
\begin{equation}\label{eq:app-pbeta}
p_\beta(\mu_B)
=
\tilde p\bigl(\mu_B,\mu_I(\mu_B)\bigr)
+
p_e\bigl(-\mu_I(\mu_B)\bigr)\,.
\end{equation}
Although this expression is parametrized by $\mu_B$, its derivative is not generally $n_B$. Along the neutral curve,
\begin{align}
\mathrm{d}p_\beta
&=
n_B\,\mathrm{d}\mu_B+n_I\,\mathrm{d}\mu_I+n_e\,\mathrm{d}\mu_e \nonumber\\
&=
n_B\,\mathrm{d}\mu_B+(n_I-n_e)\,\mathrm{d}\mu_I \nonumber\\
&=
n_B\left(\mathrm{d}\mu_B-\frac{1}{2}\mathrm{d}\mu_I\right)\,. \label{eq:app-dpbeta}
\end{align}
In the last step we used charge neutrality, $n_e=n_B/2+n_I$. Therefore
\begin{equation}\label{eq:app-dpbeta-mun}
\mathrm{d}p_\beta=n_B\,\mathrm{d}\mu_n\,,
\qquad
\mu_n=\mu_B-\frac{\mu_I}{2}\,.
\end{equation}
The natural one-dimensional chemical potential after imposing beta equilibrium and charge neutrality is thus the neutron chemical potential
\begin{equation}\label{eq:app-mubeta}
\mu_\beta:= \mu_n \,.
\end{equation}

The corresponding energy density is
\begin{align}
e_\beta
&=
\tilde e+e_e \nonumber\\
&=
-(\tilde p+p_e)+\mu_B n_B+\mu_I n_I+\mu_e n_e \nonumber\\
&=
-p_\beta+\mu_B n_B+\mu_I(n_I-n_e) \nonumber\\
&=
-p_\beta+\left(\mu_B-\frac{\mu_I}{2}\right)n_B \,. \label{eq:app-ebeta-derivation}
\end{align}
Hence
\begin{equation}\label{eq:app-ebeta}
e_\beta=-p_\beta+\mu_n n_B\,.
\end{equation}
After imposing beta equilibrium and charge neutrality, the cold EOS can therefore be written in the standard one-chemical-potential form
\begin{equation}
p_\beta=p_\beta(\mu_n)\,,\quad n_B=\frac{\mathrm{d} p_\beta}{\mathrm{d}\mu_n}\,,\quad e_\beta=-p_\beta+\mu_n n_B \,.
\label{eq:one-mu-beta-EOS}
\end{equation}

For matching to a low-density beta-equilibrated input EOS, such as $\chi$EFT, one may equivalently start from $p_\beta^{\rm low}(n_B)$ and $e_\beta^{\rm low}(n_B)$ and define
\begin{equation}\label{eq:app-mulow}
\mu_n^{\rm low}(n_B)=\frac{e_\beta^{\rm low}(n_B)+p_\beta^{\rm low}(n_B)}{n_B}\,.
\end{equation}
At a chosen low-density matching point $n_{0,L}$, the boundary data are then
\begin{equation}\label{eq:app-lowbc}
\begin{aligned}
\mu_{n,L}&=\mu_n^{\rm low}(n_{0,L})\,,\qquad p_{0,L}=p_\beta^{\rm low}(n_{0,L})\,,\\
e_{0,L}&=-p_{0,L}+\mu_{n,L}\,n_{0,L}\,.
\end{aligned}
\end{equation}

At finite $T$, in all calculations an entropy term will occur that only adds $s\,\mathrm{d}T$ to $\mathrm{d}p_\beta$ and does not affect the charge-neutrality condition.

\section{The SDP method}\label{app:SDP}

In this appendix we will outline a numerical routine, based on a standard log-barrier method~\cite{Boyd2004}, that can be employed to solve the SDP defined in Eq.~\eqref{eq:sdp}. We have an ansatz for the pressure, $p(\mu,T;\vec{\theta})$ in our domain $\mathcal{D}$ which depends affinely on a set of parameters that we collect in a vector $\vec{\theta}$. The goal of the numerical routine is to find the $\vec{\theta}^*$ that maximizes the auxiliary variable $t$ while simultaneously respecting the two side constraints \textit{i}) $\mathcal{A}_{\vec{\theta}} - t \mathds{1} \succ 0$ in the whole domain $\mathcal{D}$ and \textit{ii}) $n(\mu_L,T;\vec{\theta})> 0$ for all $T$ at the $\mu = \mu_L$ slice. Condition \textit{i}) is equivalent to demanding that the smallest eigenvalue of $\mathcal{A}$ is larger than $t$. The strategy now is to discretize the problem on a grid $(\mu_i,T_j) \in \mathcal{D}$ and then formulate it as an unconstrained optimization problem of a target function $\phi(\vec{\theta},t)$ such that a Newton-Raphson method can be used to obtain the maximal $t$. To this end, we introduce the notation $M_{ij}(\vec{\theta},t) :=\mathcal{A}_{ij}(\vec{\theta}) - t \mathds{1}$ where $\mathcal{A}_{ij} := \mathcal{A}(\mu_i,T_j)$ and combine our variables in a vector $\vec{z} := (\vec{\theta},t)^\intercal $. This allows us to compactly define the target function

\begin{equation}
\phi(\vec{z}) := -z_t - \tau \sum_{i,j} \log\det M_{ij}(\vec{z}) - \tau \sum_{k} \log n(\mu_L,T_k;\vec{z})\,.
\end{equation}

The first term favors the intended increase of $t$ while the second term diverges if $\text{det}(M) \rightarrow 0$ at one or more grid points inside the domain. If a suitable initial guess $\vec{z}_0$ satisfies $M \succ 0$, then continuously moving to variables which violate the positive definiteness condition must cause a vanishing determinant somewhere. Therefore, the log barrier keeps $M$ strictly positive definite. Since the Newton method does not update $\vec{z}$ continuously but rather discretely, a damped Newton method is employed, which shortens steps that would otherwise leave the strictly feasible region. The log barrier in the third term enforces the positive density condition on the $\mu_L$ slice through the same logic. The parameter $\tau$ weights the barrier terms against the objective $-t$. To find an initial guess that has $M$ positive definite we first fix a random $\vec{\theta}_0$ with $n(\mu_L,T_k;\vec{\theta}_0)>0$ for all $k$ and then choose a $t_0$ such that $M_{ij}(\vec\theta_0,t_0)\succ 0$ for all $i,j$. To compute the next Newton step we need the gradient and Hessian of $\phi$, whose components are given by

\begin{align}
\frac{\partial \phi}{\partial z_a} &= -\delta_{a t} - \tau \sum_{i,j} \mathrm{tr}\!\left( M_{ij}^{-1}\, \frac{\partial M_{ij}}{\partial z_a} \right) \nonumber \\
&\quad - \tau \sum_{k} \frac{1}{n(\mu_L,T_k)}\, \frac{\partial n(\mu_L,T_k)}{\partial z_a}\,,
\end{align}

\begin{align}
H_{ab}&= \tau \sum_{i,j} \mathrm{tr}\!\left( M_{ij}^{-1}\, \frac{\partial M_{ij}}{\partial z_a}\, M_{ij}^{-1}\, \frac{\partial M_{ij}}{\partial z_b} \right) \nonumber \\
&\quad + \tau \sum_{k} \frac{1}{n(\mu_L,T_k)^2}\, \frac{\partial n(\mu_L,T_k)}{\partial z_a}\, \frac{\partial n(\mu_L,T_k)}{\partial z_b}\,.
\end{align}

The next Newton step is now obtained by solving

\begin{equation}
    H \,\delta \vec{z}_n = -\vec{\nabla}\phi\,.
\end{equation}

To prevent the updated variables from having $M(\vec{z}_{n+1}) \nsucc 0$ or $n(\mu_L,T_k;\vec{z}_{n+1})\leq 0$, a damping is employed by introducing an $\alpha \in \mathbb{R}$ which acts as a damping coefficient for the computation of the next step

\begin{equation}
    \vec{z}_{n+1} = \vec{z}_{n} + \alpha \,\delta\vec{z}_{n}\,.
\end{equation}

To compute $\alpha_{\max}$ such that $M(\vec{z}_{n+1}) \succ 0$ (for each grid point $(i,j)$; we suppress the indices $i,j$ in the following) we expand

\begin{equation}\label{eq:newm}
M(\vec{z}_{n+1}) = M(\vec{z}_n)+ \alpha \, \underbrace{\sum_a \delta z_a \frac{\partial M}{\partial z_a}}_{:= \Delta M}\,.
\end{equation}

This expansion is exact, because $M$ only depends affinely on $\vec{z}$. Since $M$ is symmetric and positive definite, we can perform a \textit{Cholesky decomposition} by disassembling $M = L L^\intercal$ with $L$ being a lower triangular matrix. Defining $S := L^{-1} \Delta M L^{-\intercal}$ and inserting it into Eq.~\eqref{eq:newm} yields

\begin{equation}
      M + \alpha \Delta M =  L(\mathds{1}+\alpha S)L^\intercal\,.
\end{equation}
Multiplying by the invertible matrix $L$ from the left and $L^\intercal$ from the right is only a change of basis, which leaves the signs of the eigenvalues unchanged (Sylvester's law of inertia). The right side being positive definite is therefore equivalent to $\mathds{1}+\alpha S$ being positive definite. And since positive definiteness is equivalent to all eigenvalues being positive, we can compute the eigenvalues $s_i$ of $S$ and conclude

\begin{equation}\label{eq:dec}
    M +\alpha \Delta M \succ 0 \Leftrightarrow 1+ \alpha s_i > 0\quad \forall i\,.
\end{equation}

We therefore arrive at a simple decision rule for $\alpha_{\max}^{ij}$ at each grid point $(\mu_i,T_j)$, where we reintroduce the indices to stress that the computation has to be done at every grid point in the domain. The decision rule coming from Eq.~\eqref{eq:dec} reads

\begin{equation}
  \alpha_{\max}^{ij} =
  \begin{cases}
    -\dfrac{1}{s_{\min}^{ij}}, & \text{if } s_{\min}^{ij} < 0,\\[2ex]
    \infty, & \text{if } s_{\min}^{ij} \geq 0.
  \end{cases}
\end{equation}

While $\alpha_{\max}^{ij}$ ensures positive definiteness of $M$ at each iteration, $n(\mu_L,T) > 0$ could still be violated. We therefore repeat the analysis for the density condition by expanding
  
 \begin{equation}
     n(\mu_L,T_k;\vec{z}_n+\alpha\,\delta\vec{z}_n)=n(\mu_L,T_k)+\alpha\sum_a \frac{\partial n(\mu_L,T_k)}{\partial z_a}\delta z_a\,.
 \end{equation}
 
Because the two terms are just numbers and not matrices, the right-hand side stays positive for $\alpha<\alpha_k$ with

\begin{equation}
 \alpha_k =
  \begin{cases}
    -\dfrac{n(\mu_L,T_k)}{\sum_a \frac{\partial n(\mu_L,T_k)}{\partial z_a}\,\delta z_a}, & \text{if } \sum_a \frac{\partial n(\mu_L,T_k)}{\partial z_a}\,\delta z_a < 0,\\[2ex]
    \infty, & \text{otherwise.}
  \end{cases}
\end{equation}

So that finally, we can compute $\alpha = \min(1,0.95\,\alpha_{\max})$ with $\alpha_{\max}:=\min\big(\min_{i,j}\alpha_{\max}^{ij},\,\min_k\alpha_k\big)$, where the factor $0.95$ keeps $\vec{z}_{n+1}$ strictly inside the feasible region. A standard stop condition for the multivariate Newton method is to compute the Newton decrement 

\begin{equation}
    \lambda_D^2 := -\vec{\nabla}\phi \cdot \delta \vec{z}_n\,, 
\end{equation}

and stop once it is smaller than a prescribed $\varepsilon$. As long as $\tau>0$ the minimum of $\phi$ lies strictly inside the feasible region. Therefore, the resulting $t$ is slightly smaller than the true maximum of the SDP. The smaller $\tau$ is set, the weaker is the effect of the log barrier and the closer the minimum moves to the boundary, where the optimum of the SDP is located. Therefore in practice, $\tau$ is not fixed to a single small value, but we rather solve the SDP multiple times with decreasing $\tau$. Each solution $\vec{\theta}^*$ and $t$ is then used as the initial guess for the next computation, in which $\tau$ is reduced by a constant factor, $\tau_{m+1}=\kappa\,\tau_m$ with $0<\kappa<1$. Since the previous minimum is strictly feasible, it is a valid starting point and already close to the new minimum, so only a few Newton steps are needed per stage. This is repeated until $\tau$ falls below a prescribed threshold; the final point is our numerical approximation of the maximizer $(\vec{\theta}^*,t^*)$.

\begin{figure*}[!t]
    \centering
    \includegraphics[width=\textwidth]{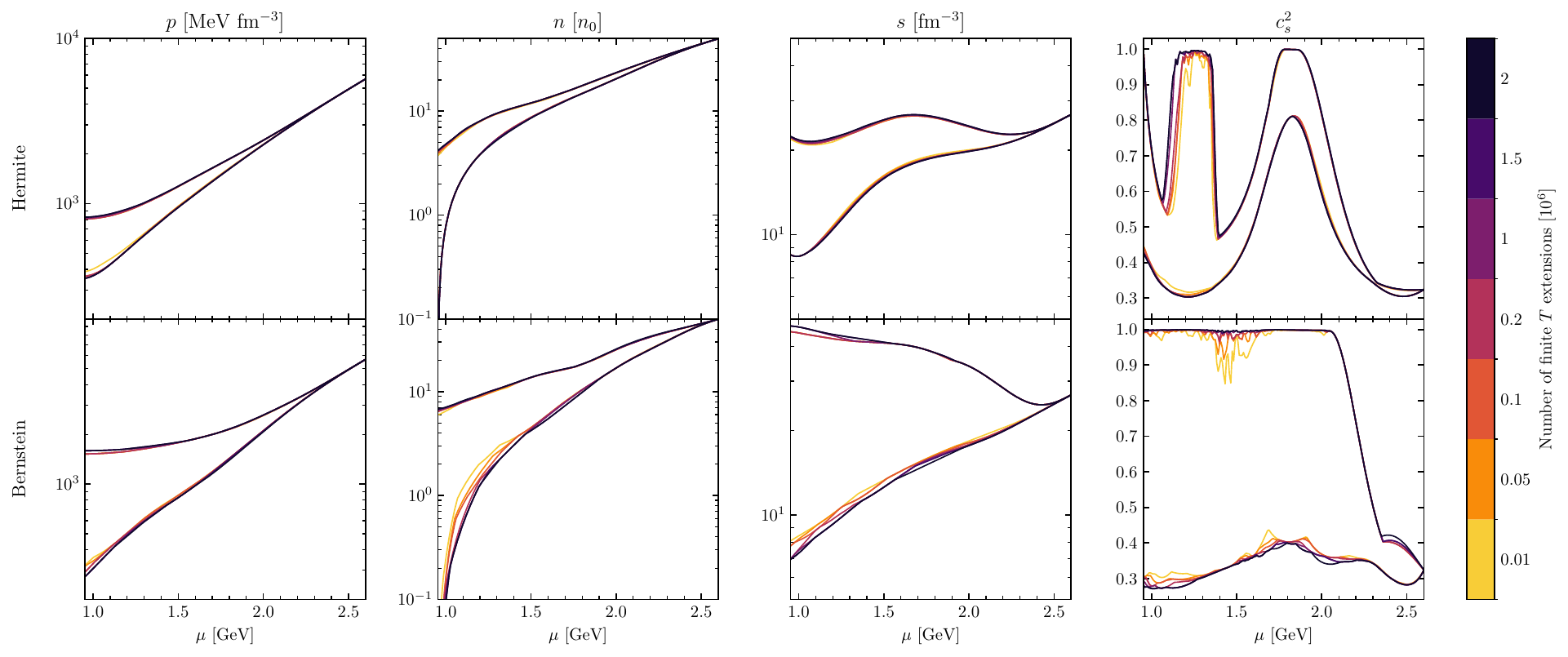}
    \caption{The envelopes of $p$, $n$, $s$ and $c_s^2$ at $T = 100$~MeV for the cold EOS of our ensemble with the highest likelihood, as a function of the number of temperature extensions, i.e.\ random-walk steps. \textit{Top:} Hermite extension. \textit{Bottom:} Bernstein extension. The maximum number of steps is $2 \times 10^6$.}
    \label{fig:hermite_vs_bernstein_convergence}
\end{figure*}
\section{Convergence of temperature extensions}\label{sec:convergence}

\begin{figure*}[!t]
    \centering
    \includegraphics[width=\textwidth]{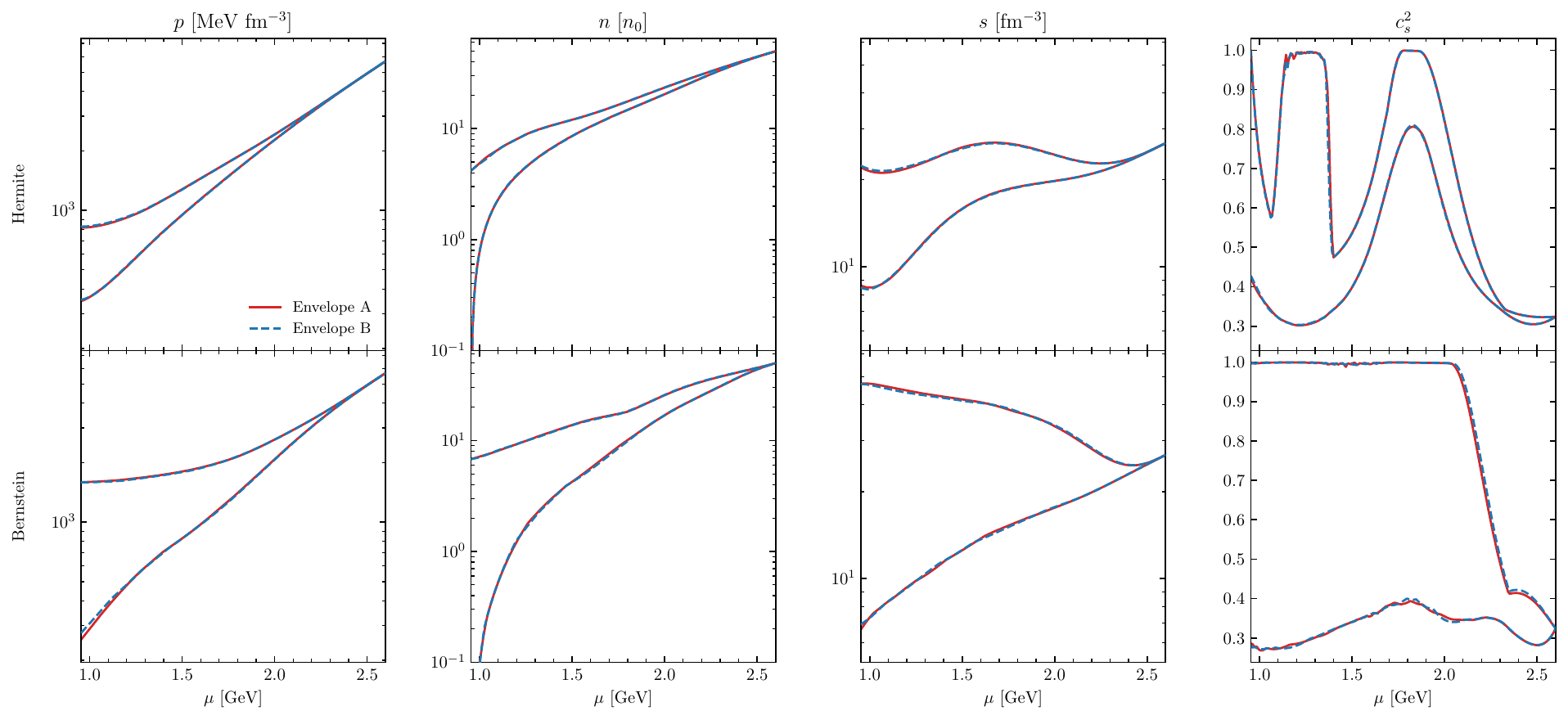}
    \caption{Envelopes of $p$, $n$, $s$ and $c_s^2$ for the cold EOS with the highest likelihood in our ensemble. For each extension, two random walks were started from the two extremal starting points, each computing $2\times 10^6$ temperature extensions. The blue and red hatched areas show the envelopes of the Bernstein extension, the green solid and gold dashed lines those of the Hermite extension, each color corresponding to one of the two starting points.}
    \label{fig:hermite_vs_bernsteinenvelope}
\end{figure*}

In this appendix we will further motivate the usage of the Bernstein and Hermite extensions and analyze both models in terms of convergence. In Sec.~\ref{sec:method} we demonstrate that the set of admissible temperature extensions of a given cold EOS can be explored by performing a random walk inside the convex set $\varphi_{\text{ext.}}$. When specifying basis functions $g_0,...,g_{N}$ as in Eq.~\eqref{eq:lift}, every EOS is uniquely defined by its parameter vector $\vec{\theta} \in \mathbb{R}^N$ and the set of EOSs that are parametrizable by this ansatz is $\varphi_{\text{ext.}} \subset \varphi$. Ideally, one desires to accomplish three things: i) Have the $g_i$ and $N$ probe $\varphi$ as closely as possible. ii) For a feasible number of steps, have the envelopes of $p,n,s,c_s^2$ converge in our domain $\mathcal{D}$. And iii), have the ensemble of solutions shown in Fig.~\ref{fig:panel_hermite} and Fig.~\ref{fig:panel_bernstein} be independent of where the random walk starts. Because we use a specific temperature extension, it is not possible to probe how well i) is satisfied. Still, one can use basis functions $g_i$ that offer sufficient degrees of freedom in the $\mu$ and $T$ directions and allow the free parameters to vary the pressure surface through the whole domain. In addition, one could be tempted to choose the number of basis functions $N$ very high. While a sufficiently high value of $N$ is indeed necessary to have sufficient degrees of freedom, increasing the dimensionality of a bounded convex set, which $\varphi_{\text{ext.}}$ is, causes the majority of its volume to concentrate near its boundary~\cite{Ball1997}. This can cause a random walk algorithm to be stuck in the regime close to the initial point for a high number of steps, which we observed when experimenting with pressure models that have $N \gtrsim 10$. Conditions ii) and iii) can be probed though. Starting with ii), we take the cold EOS from our ensemble with the highest likelihood and compute $2 \times 10^6$ temperature extensions using both the Hermite and the Bernstein extensions. Figure~\ref{fig:hermite_vs_bernstein_convergence} shows the envelope of $p,n,s,c_s^2$ as a function of the number of temperature extensions from that computation. For simplicity, we show the results only for the $T = 100$ MeV slice, where we expect our models to be least constrained by the boundary data. For both pressure models, it can be clearly seen that the envelopes converge to a bound. As expected, the speed of sound, being the quantity dependent on a high number of derivatives, converges slowest. Motivated by these results we deemed $10^5$ temperature extensions as well enough converged to use for a larger number of cold EOSs. To probe iii), we repeated the computation from ii) with a slight change: for each model, we computed the $2 \times 10^6$ temperature extensions twice, starting from two different points in $\varphi_{\text{ext.}}$. The two starting points were pre-determined by numerically maximizing $|\vec{\theta}_1-\vec{\theta}_2|$ such that $p(\mu,T;\vec{\theta}_1),\,p(\mu,T;\vec{\theta}_2) \in \varphi_{\text{ext.}}$. In other words, these are the two elements of $\varphi_{\text{ext.}}$ whose parameter vectors have maximal Euclidean distance. We use two maximally distant starting points because they are a stringent test: if walks started from these two extreme points yield the same envelopes, any other pair of starting points, being closer together, should do so as well. The result can be seen in Fig.~\ref{fig:hermite_vs_bernsteinenvelope}, again for the $T = 100$ MeV slice. There, the shaded (hatched and non-hatched) areas show the envelopes for the Bernstein extension and the lines (solid and dashed) the envelopes of the Hermite extension. Within each extension, the two envelopes agree: the blue and the red hatched areas coincide for the Bernstein extension, and the green solid and the gold dashed lines coincide for the Hermite extension. Hence, after a sufficient number of steps, the envelope of each extension does not depend on the starting point. The two extensions themselves differ from each other, as the Bernstein envelope is larger than the Hermite one. While we only show this for a single cold EOS, internal checks revealed that this behavior is caused by the relatively low dimensionality of the ansatz $(N=6 \text{ for Hermite and } N = 8 \text{ for Bernstein})$ and independent of the cold EOS used.

\bibliography{main.bib}
\end{document}